\documentclass[acmsmall,screen,nonacm]{acmart}
\setcopyright{none}
\usepackage{comment,needspace}
\usepackage{cleveref}
\crefname{observation}{observation}{observations}
\Crefname{observation}{Observation}{Observations}
\crefname{claim}{claim}{claims}
\Crefname{claim}{Claim}{Claims}
\crefname{conjecture}{conjecture}{conjectures}
\Crefname{conjecture}{Conjecture}{Conjectures}
\crefname{question}{question}{questions}
\Crefname{question}{Question}{Questions}

\usepackage{tikz}
\usetikzlibrary{arrows.meta,calc,fit,backgrounds,positioning}
\definecolor{lbink}{HTML}{233243}
\definecolor{lbjoin}{HTML}{426482}
\definecolor{lbclique}{HTML}{527696}
\definecolor{lbind}{HTML}{548A82}
\definecolor{lbhub}{HTML}{78679A}
\definecolor{lbtriangle}{HTML}{AF8150}
\tikzset{
  lbset/.style={rounded corners=3pt,line width=.65pt,inner sep=0pt},
  lbindependent/.style={lbset,draw=lbind,dashed,fill=lbind!5,
    minimum width=2.05cm,minimum height=1.20cm},
  lbvertex/.style={circle,fill=lbink,draw=lbink,inner sep=0pt,minimum size=3.6pt},
  lbedge/.style={draw=lbink!70,line width=.55pt},
  lbjoinedge/.style={draw=lbjoin,line width=1.15pt,line cap=round},
  lbtiny/.style={font=\scriptsize,text=black,inner sep=1pt}
}
\newcommand{\LowerBoundDiagram}[3]{%
\begin{tikzpicture}[font=\small,text=black]
  \path[use as bounding box] (-4.02,-1.88) rectangle (3.70,1.60);
  \node[lbset,draw=lbhub,fill=lbhub!6,
    minimum width=1.40cm,minimum height=1.65cm] (H) at (0,0) {};
  \node at (0,1.16) {$H=K_3$};
  \node[lbindependent] (X) at (2.62,.88) {};
  \node[lbindependent] (Y) at (2.62,-1.12) {};
  \node at (2.62,1.23) {$A$};
  \node at (2.62,-.77) {$B$};
  \node[lbtiny] at (2.62,.54) {$|A|=#2$};
  \node[lbtiny] at (2.62,-1.46) {$|B|=#3$};
  \foreach \lbdx in {-.52,-.30,.30,.52}{
    \node[lbvertex,fill=lbind,draw=lbind,minimum size=3pt]
      at (2.62+\lbdx,.88) {};
    \node[lbvertex,fill=lbind,draw=lbind,minimum size=3pt]
      at (2.62+\lbdx,-1.12) {};
  }
  \node[font=\scriptsize] at (2.62,.88) {$\cdots$};
  \node[font=\scriptsize] at (2.62,-1.12) {$\cdots$};
  \def\lbkind{#1}\def\lbsplitkind{split}%
  \ifx\lbkind\lbsplitkind
    \node[lbset,draw=lbclique,fill=lbclique!6,
      minimum width=2.05cm,minimum height=1.65cm] (W) at (-2.95,0) {};
    \node at (-2.95,.48) {$W=K_{4t}$};
    \foreach \lbname/\lbdx/\lbdy in {w1/-.44/.03,w2/.44/.03,w3/-.44/-.56,w4/.44/-.56}
      \coordinate (\lbname) at (-2.95+\lbdx,\lbdy);
    \foreach \lbu/\lbv in {w1/w2,w1/w3,w1/w4,w2/w3,w2/w4,w3/w4}
      \draw[lbedge,draw=lbclique!85] (\lbu)--(\lbv);
    \foreach \lbv in {w1,w2,w3,w4}\node[lbvertex] at (\lbv) {};
  \else
    \node[lbset,draw=lbtriangle,fill=lbtriangle!6,
      minimum width=2.05cm,minimum height=1.65cm] (W) at (-2.95,0) {};
    \node at (-2.95,.49) {$W=mK_3$};
    \foreach \lbtag/\lbxx in {L/-3.48,R/-2.42}{
      \coordinate (\lbtag1) at (\lbxx,.07);
      \coordinate (\lbtag2) at (\lbxx-.23,-.36);
      \coordinate (\lbtag3) at (\lbxx+.23,-.36);
      \draw[lbedge,draw=lbtriangle] (\lbtag1)--(\lbtag2)--(\lbtag3)--cycle;
      \foreach \lbj in {1,2,3}\node[lbvertex] at (\lbtag\lbj) {};
    }
    \node[font=\scriptsize] at (-2.95,-.14) {$\cdots$};
    \node[lbtiny] at (-3.48,-.64) {$T_1$};
    \node[lbtiny] at (-2.42,-.64) {$T_m$};
  \fi
  \draw[lbjoinedge] (W.east)--node[midway,above=3pt,font=\scriptsize] {$\Join$}(H.west);
  \draw[lbjoinedge] (H.north east)--node[midway,above=3pt,font=\scriptsize] {$\Join$}(X.west);
  \coordinate (aa) at (-.34,.32);
  \coordinate (bb) at (.34,.32);
  \coordinate (cc) at (0,-.42);
  \draw[lbedge] (aa)--(bb)--(cc)--cycle;
  \draw[lbjoinedge] (cc)--(Y.west);
  \node[lbvertex,label={[font=\small]above:$x$}] at (aa) {};
  \node[lbvertex,label={[font=\small]above:$y$}] at (bb) {};
  \node[lbvertex,label={[font=\small]below left:$z$}] at (cc) {};
\end{tikzpicture}%
}

\newif\ifshowrevisions
\showrevisionstrue

\definecolor{rewritten}{RGB}{204,0,0}

\newtheorem{theorem}{Theorem}[section]

\newtheorem{lemma}[theorem]{Lemma}
\newtheorem{proposition}[theorem]{Proposition}
\newtheorem{observation}[theorem]{Observation}

\theoremstyle{acmdefinition}
\newtheorem{claim}{Claim}
\theoremstyle{acmplain}
\newenvironment{claimproof}{\begin{proof}[Proof of Claim~\theclaim]}{\end{proof}}

\newcommand{\C}{\mathcal{C}}

\newcommand{\vc}{\tau}

\newcommand{\PoS}{{\rm{PoS} }}
\newcommand{\NE}{{\rm{NE}}}
\newcommand{\sw}{{\mathtt{sw}}}

\newcommand{\tw}{{\mathtt{tw}}}
\newcommand{\pw}{{\mathtt{pw}}}

\begin{document}
\title[Price of Stability of Fractional Hedonic Games]{Tight Bounds for the Price of Stability of Simple Symmetric Fractional Hedonic Games}
\thanks{Preliminary results of this paper were presented as a contributed talk at the 25th Indonesia-Japan Conference on Discrete and Computational Geometry, Graphs, and Games (IJCDCG$^3$ 2023), Bali, Indonesia, September 22--24, 2023.}

\author{Tesshu Hanaka}
\orcid{0000-0001-6943-856X}
\affiliation{%
  \institution{Faculty of Information Science and Electrical Engineering, Kyushu University}
  \city{Fukuoka}
  \state{Fukuoka}
  \country{Japan}}

\author{Airi Ikeyama}
\orcid{0009-0002-0625-1268}
\affiliation{%
  \institution{Tochi Junior High School}
  \city{Nagoya}
  \state{Aichi}
  \country{Japan}}

\author{Hirotaka Ono}
\orcid{0000-0003-0845-3947}
\affiliation{%
  \institution{Graduate School of Informatics, Nagoya University}
  \city{Nagoya}
  \state{Aichi}
  \country{Japan}}
\renewcommand{\shortauthors}{Hanaka, Ikeyama, and Ono}

\begin{abstract}
In this paper, we investigate the price of stability in simple symmetric fractional hedonic games.
We show that, in the worst case, the price of stability is $\Theta(n)$ on general graphs and $\Theta(\sqrt{n})$ on split graphs, where $n$ is the number of vertices. The former result resolves the open problem posed by [Bil\`o et al., J. Artif. Intell. Res. 62 (2018), 315–371]. The lower bound of $\Omega(n)$ holds even on $2$-trees of pathwidth two, which are planar graphs of treewidth two. We also show that the price of stability is at most the vertex cover number of the graph, whereas it cannot be bounded by any function of treewidth or pathwidth.
In contrast to the $\Theta(\sqrt{n})$ bound for split graphs, the price of stability is less than $2$ when every vertex of the independent set has at most one neighbor in the clique. This bound is tight.

\end{abstract}

\maketitle

\section{Introduction}
A hedonic game models coalition formation in which each agent has its own preferences over coalitions~\cite{Dreze1980}. The agents selfishly attempt to form coalitions that maximize their own utilities.
To represent preferences succinctly, hedonic games on graphs have been studied~\cite{handbook2016}.
Although an additively separable hedonic game gives a succinct expression of preferences and simply models coalition formation, it does not normalize utility by the size of a coalition. Generally, in coalition formation, large coalitions sometimes have negative effects on agents. To capture this effect, the \emph{fractional hedonic game (FHG)} was introduced as a special class of hedonic games~\cite{Aziz2019}. In an FHG, an agent's utility is the sum of the values that it assigns to the other agents in its coalition, divided by the coalition size.
Thus, an agent prefers a coalition in which a large fraction of the members are valued highly.
For example, in the formation of political parties, a politician may prefer a party with a large fraction of like-minded members~\cite{Aziz2019}.
FHGs also model the Bakers and Millers setting, in which buyers and sellers prefer markets with many trading partners and few competitors~\cite{Aziz2019,Bilo2018}.
Moreover, FHGs provide a framework for network clustering~\cite{Aziz2019}.

An FHG is defined on a graph whose vertices represent the agents, and the coalitions are formed by partitioning the vertex set; such a partition is called a \emph{coalition structure}.
As explained above, the utility of an agent is the total weight of the edges between the agent and the other agents in its coalition, divided by the coalition size.
Thus, an agent prefers a smaller coalition if the sets of neighbors among coalitions are the same.
The \emph{social welfare} of a coalition structure is the total utility of all agents.

One of the desirable coalition structures would be a \emph{socially optimal coalition structure} that has the maximum social welfare.
In contrast, we call a coalition structure \emph{stable} if no agent benefits from leaving its coalition and joining another one, that is, if every agent is content with its current coalition.
This notion is known as \emph{Nash stability}. Note that a deviating agent does not need the consent of the members of the coalition that it joins.
However, a socially optimal coalition structure is not necessarily stable.

The price of stability (PoS)~\cite{Anshelevich2008} measures how much social welfare must be sacrificed to achieve stability.
It is the ratio of the maximum social welfare to the maximum social welfare of a stable coalition structure.
Thus, for a graph $G$, we have $\PoS(G)=1$ if and only if some socially optimal coalition structure of $G$ is stable.
On the other hand, a large PoS implies that every stable coalition structure has much smaller social welfare than a socially optimal one.
The PoS is a natural measure when a central authority can propose a coalition structure but cannot prevent agents from deviating from it~\cite{Anshelevich2008,Bilo2018}.
In this case, the best proposal from which no agent deviates is a stable coalition structure of maximum social welfare.
In this paper, we study the PoS of simple symmetric FHGs, which are the simplest setting of FHGs~\cite{Aziz2019}.
In these games, every agent values each of its neighbors in an unweighted undirected graph at $1$ and every other agent at $0$.
Thus, the utility of an agent is the number of its neighbors in its coalition divided by the size of the coalition, and hence agents prefer small and densely connected coalitions.

For general graphs, the known bounds on the PoS have been far apart.
Bil\`o et al.~\cite{Bilo2018} give an upper bound of $n-1$, where $n$ is the number of vertices, and a lower bound of $2$.
Kaklamanis et al.~\cite{KaklamanisKPP21} subsequently improve the lower bound to $\frac{\sqrt{6}+2}{2}\approx2.2247$.
Thus, it was not known whether the PoS on general graphs is bounded by a constant.
Indeed, Bil\`o et al.~\cite{Bilo2018} highlighted this case as the main open problem, and Kaklamanis et al.~\cite{KaklamanisKPP21} conjectured that the PoS is bounded by a constant.
Because of this large gap, many studies have focused on restricted graph classes, as summarized in \Cref{table:generalresult}.

Previous studies show that graphs without triangles have small PoS.
For graphs of girth at least $4$, that is, triangle-free graphs, Bil\`o et al.~\cite{Bilo2018} show that the PoS is at most $18/7$.
Moreover, the PoS is at most $6(3-2\sqrt{2})\approx 1.0294$ for bipartite graphs~\cite{Bilo2018}, and it is exactly $1$ for graphs of girth at least $5$~\cite{KaklamanisKPP21}.
Note that the PoS of a triangle-free graph can still exceed $1$, as shown by the lower bound for bipartite graphs~\cite{Bilo2018}.
In contrast, much less is known for graphs with triangles.
Since every graph whose PoS exceeds $18/7$ contains a triangle, the large gap between the known bounds for general graphs concerns only graphs with triangles.

On the other hand, triangles are ubiquitous in social networks.
For example, two people who have a common friend tend to become friends, which is known as triadic closure~\cite{EasleyK10}.
Moreover, many social networks have communities, that is, groups of people that are densely connected inside~\cite{GirvanN02}, and such groups usually contain many triangles.
Therefore, it is natural to ask how much social welfare must be sacrificed to achieve stability in such networks.

Motivated by these observations, we study the PoS on graphs with many triangles.
In addition to general graphs, we focus on split graphs and block split graphs.
Each graph in these classes consists of a clique and an independent set.
The two classes differ in how the independent set is attached to the clique.

These classes are natural for the following two reasons.
First, in social network analysis, the discrete core--periphery model recommended by Borgatti and Everett~\cite{BorgattiE00} corresponds exactly to a split graph.
In this model, the core is complete, the periphery is independent, and ties between the core and the periphery are unrestricted.
Moreover, a split graph with a large core contains many triangles.
A block split graph represents the case in which each peripheral agent has at most one tie to the core, for example, when each central agent has its own exclusive contacts.
Second, split graphs form a fundamental class in graph theory~\cite{BrandstadtLS99}.
For example, almost all chordal graphs are split graphs, in the sense that the fraction of split graphs among the labeled chordal graphs with $n$ vertices tends to $1$ as $n\to\infty$~\cite{BenderRW85}.

We also consider whether the PoS can be bounded by structural graph parameters.
Bil\`o et al.~\cite[Lemma~1]{Bilo2018} show that the maximum social welfare of a graph $G$ is less than twice the vertex cover number~$\tau(G)$ of $G$.
This implies that $\PoS(G)<2\tau(G)$ for every graph $G$ with at least one edge, and hence the PoS is bounded by a constant if $\tau(G)$ is bounded by a constant.
Since every graph $G$ satisfies $\tw(G)\le\pw(G)\le\tau(G)$, it is natural to ask whether such a bound extends to treewidth or pathwidth.

\begin{table}[tb]
\centering
\caption{$\PoS(G)$ in simple symmetric fractional hedonic games, where $\tw(G)$, $\pw(G)$, and  $\tau(G)$ denote the treewidth, the pathwidth, and the vertex cover number of $G$.}
\label{table:generalresult}
\begin{tabular}{@{}lll@{}}
\toprule
 class & lower bound   & upper bound   \\
\midrule
 general & $\Omega(n)$ [\Cref{thm:pos:2tree}]    & $\min\{\frac{n}{4},\tau(G)\}$ [\Cref{thm:pos:general}] \\
 planar, $\tw(G)=\pw(G)=2$ & $\Omega(n)$ [\Cref{thm:pos:2tree}] & $O(n)$ [\Cref{thm:pos:general}] \\
 girth $\ge 4$ &   $1.0025$  \cite{Bilo2018}  & $\frac{18}{7}$ \cite{Bilo2018}  \\
 bipartite &   $1.0025$  \cite{Bilo2018} &  $1.0295$  \cite{Bilo2018} \\
 girth $\ge 5$   & $1$ \cite{KaklamanisKPP21} & $1$ \cite{KaklamanisKPP21} \\
 tree & $1$ \cite{Bilo2018}& $1$ \cite{Bilo2018}  \\
 split &  $\Omega(\sqrt{n})$ [\Cref{thm:split:lower}] &  $O(\sqrt{n})$ [\Cref{thm:split:upper}] \\
 block split &   $2$ \cite{Bilo2018} &  $2$ [\Cref{thm:blocksplit:pos2}] \\
 complete & $1$ [\Cref{prop:pos:1}] & $1$ [\Cref{prop:pos:1}]\\
 \bottomrule
\end{tabular}

\end{table}

\subsection{Our contribution}
We give upper and lower bounds on the PoS for general graphs, split graphs, and block split graphs, as summarized in \Cref{table:generalresult}.

First, we show that $\PoS(G)\le\min\{n/4,\tau(G)\}$ for every graph $G$ with at least four vertices and at least one edge.
This improves the known upper bounds of $n-1$ and $2\tau(G)$~\cite{Bilo2018}.
Moreover, we give a family of $2$-trees of pathwidth two whose PoS is $\Omega(n)$.
This improves the lower bound of $(\sqrt{6}+2)/2\approx2.2247$ by Kaklamanis et al.~\cite{KaklamanisKPP21}.
Together with the upper bound above, the PoS on general graphs is $\Theta(n)$ in the worst case, which resolves the main open problem posed by Bil\`o et al.~\cite{Bilo2018}.
This bound holds even on planar graphs of treewidth and pathwidth two.
Hence, in contrast to the vertex cover number, the PoS cannot be bounded by any function of treewidth or pathwidth.
Note that every graph $G$ of treewidth one, that is, every forest with at least one edge, has $\PoS(G)=1$~\cite{Bilo2018}.
Therefore, two is the smallest treewidth for which the PoS is not bounded by any constant.
Furthermore, planar graphs are sparse, since every planar graph with $n\ge3$ vertices has at most $3n-6$ edges.
Thus, the PoS is not bounded by any constant even on sparse graphs.

We then show that $\PoS(G)=O(\sqrt{n})$ for every split graph $G$, and that this bound is tight up to a constant factor.
Our lower bound improves the lower bound of $2$ by Bil\`o et al.~\cite{Bilo2018}.
In contrast, we show that $\PoS(G)<2$ for every block split graph $G$.
This bound is tight, since the lower bound of $2$ for general graphs by Bil\`o et al.~\cite{Bilo2018} is in fact obtained by block split graphs.
Hence, if every vertex of the independent set has at most one neighbor in the clique, then the worst-case PoS drops from $\Theta(\sqrt{n})$ to $2$.
This shows that how the independent set is attached to the clique has a large effect on the PoS.

\subsection{Related work}\label{sec:related}

Several notions of stability have been studied for FHGs.
For unrestricted FHGs, Bil\`o et al.~\cite{Bilo2018} show that Nash stable partitions need not exist.
Brandl, Brandt, and Strobel~\cite{BrandlBS15} show that even individually stable partitions need not exist.
On the other hand, for FHGs on undirected graphs with nonnegative edge weights, the grand coalition is always Nash stable~\cite{Bilo2018}.
For these games, Bil\`o et al.~\cite{Bilo2018} also show that the price of anarchy is at most $n-1$.
Here, the price of anarchy is the ratio of the maximum social welfare to the minimum social welfare of a Nash stable coalition structure.
Since the PoS is at most the price of anarchy, the PoS of these games is also at most $n-1$.
Moreover, there exist weighted stars whose PoS is $\Omega(n)$~\cite{Bilo2018}.
In contrast to Nash stability, Aziz et al.~\cite{Aziz2019} show that the core can be empty for simple symmetric FHGs.
Relaxations of core stability have also been proposed~\cite{FanelliMM21,FanelliMM25,DemeulemeesterP23,CarosiMM19,FioravantiFKV23}. Other solution concepts studied in FHGs include popularity~\cite{BrandtB22,BullingerG25} and Pareto optimality~\cite{Bullinger20,ElkindFF16}.

From a computational viewpoint, Aziz et al.~\cite{AzizGGMT15} prove that maximizing social welfare, also called utilitarian welfare, is NP-hard even for simple symmetric FHGs. They also give a polynomial-time $2$-approximation algorithm for this class. Subsequently, Flammini et al.~\cite{FlamminiKMZ21} extend this approximation guarantee to symmetric FHGs. Hanaka, Ikeyama, and Ono~\cite{HanakaIO25} study the maximization of utilitarian and egalitarian welfare on tree-like graphs, including graphs of bounded treewidth and block graphs.
For simple symmetric FHGs, maximizing social welfare is equivalent to solving \textsc{Dense Graph Partition}~\cite{DARLAY20122389,BazganCC25}, which asks for a vertex partition maximizing the sum of $|E(C)|/|C|$ over its parts.
Bazgan, Casel, and Cazals~\cite{BazganCC25} show that this problem is NP-hard even on cubic graphs, $(n-4)$-regular graphs, and dense bipartite graphs. They also give polynomial-time approximation algorithms for several graph classes.
Bullinger, Romen, and Schlenga~\cite{BullingerRS26} study social welfare maximization in an online setting. Regarding Nash stability, Bil\`o et al.~\cite{Bilo2018} prove that maximizing social welfare among Nash stable coalition structures is NP-hard.

Dynamics of deviations have also been studied. In simple symmetric FHGs, best-response dynamics may have infinite length even on bipartite graphs~\cite{Bilo2018}. Brandt, Bullinger, and Wilczynski~\cite{BrandtBW23} and Zech and Bullinger~\cite{ZechB26} study the convergence of deviation dynamics in classes of hedonic games that include FHGs.

Several variants of FHGs have been studied.
One such variant is the modified fractional hedonic game
(MFHG), in which the total value that an agent assigns to
the other members of its coalition $C$ is divided by
$|C|-1$ whenever $|C|\geq 2$.
A singleton agent receives utility zero.
Monaco, Moscardelli, and Velaj~\cite{MonacoMV20} show that
MFHGs on unweighted undirected graphs admit a strong Nash
stable outcome with maximum social welfare and hence have
a price of stability of $1$.
Another variant imposes an upper bound on coalition size.
Monaco and Moscardelli~\cite{MonacoM23} study Nash stability
in this setting.

A closely related model is the social distance game (SDG),
introduced by Br{\^a}nzei and Larson~\cite{BranzeiL11}.
In an SDG, the utility of an agent in a coalition $C$
is the sum of the reciprocals of its distances to the
other members of $C$ in $G[C]$, divided by $|C|$.
Balliu et al.~\cite{BalliuFMO19} establish a lower bound
of $6/5$ on the PoS of SDGs.
Kaklamanis et al.~\cite{KaklamanisKPP21} improve this
lower bound to $2$.

\section{Preliminaries}\label{sec:pre}

\subsection{Definitions, terminology, and notation}
We follow the book of Diestel~\cite{Diestel25} for graph-theoretic terms and notation that are not defined here.
Let $G=(V,E)$ be a finite simple undirected graph with $n=|V|\ge1$.
Unless otherwise stated, we assume throughout that $G$ has at least one edge.
For $C\subseteq V$, let $G[C]=(C,E(C))$ be the subgraph induced by $C$. For $v\in V$, let $N_G(v)$ be the set of vertices adjacent to $v$ in $G$.
When $G$ is clear from the context, we drop the subscript $G$. For $X\subseteq V$, let $N(X)=\bigcup_{v\in X}N(v)$. Moreover, for $v\in V$, let $N[v]=N(v)\cup\{v\}$ be the closed neighborhood of $v$.
The degree of $v$ is $|N_G(v)|$.

We call a vertex of degree zero an \emph{isolated vertex}. A \emph{clique} is a vertex set $K$ such that $G[K]$ is complete, and an \emph{independent set} is a vertex set $I$ such that $G[I]$ has no edge.
In particular, we call a clique of size three a \emph{triangle}.
A \emph{star} is a graph with vertex set $\{v_1,\ldots,v_n\}$ and edge set $\{\{v_1,v_j\} \mid 2\le j \le n\}$. We call $v_1$ the \emph{center}, and we call each of the other vertices a \emph{leaf}.
A \emph{double star} is a graph obtained from two stars with an edge connecting their centers.

\subsubsection{Graph classes}
For graph classes, we follow the terminology of Brandst\"adt, Le, and Spinrad~\cite{BrandstadtLS99}.
A \emph{forest} is a graph without cycles, and a \emph{tree} is a connected forest.
A graph is \emph{bipartite} if its vertex set can be partitioned into two independent sets.
A graph is \emph{planar} if it can be drawn in the plane so that no two edges cross.
A \emph{cut vertex} of a graph is a vertex whose removal increases the number of connected components.
A \emph{block} of a graph is a maximal connected subgraph without a cut vertex.
Every block is a maximal $2$-connected subgraph, a single edge, or an isolated vertex.

A \emph{$2$-tree} is a graph obtained from a single edge
by repeatedly adding a new vertex whose neighbors are
exactly the two endpoints of an existing edge~\cite{Rose74}.
We say that such a vertex is added \emph{on} the edge.
Every $2$-tree with at least three vertices is planar
and $2$-connected, since adding a vertex on an edge,
inside a face incident to the edge, preserves both properties.

\begin{figure}[htb]
\centering
\tikzset{
  bsk/.style={circle,draw=black,fill=black,line width=.55pt,
    minimum size=3.5pt,inner sep=0pt},
  bsi/.style={circle,draw=black,fill=white,line width=.55pt,
    minimum size=3.5pt,inner sep=0pt},
  bse/.style={draw=black,line width=.65pt,line cap=round}
}
\def\bsclique{%
  \path[use as bounding box] (-2.0,-1.65) rectangle (2.0,1.70);
  \coordinate (m1) at (0,.65);
  \coordinate (m2) at (-1.10,-.15);
  \coordinate (m3) at (1.10,-.15);
  \coordinate (m4) at (-.68,-1.50);
  \coordinate (m5) at (.68,-1.50);
  \foreach \i in {1,...,5}{
    \foreach \j in {1,...,5}{
      \ifnum\i<\j\relax \draw[bse] (m\i)--(m\j);\fi
    }
  }%
}
\begin{tabular}{@{}c@{\hspace{0.05\textwidth}}c@{\hspace{0.05\textwidth}}c@{}}
\begin{tikzpicture}[x=.75cm,y=.75cm]
  \bsclique
  \foreach \u in {m1,m2,m3,m4,m5} \node[bsk] at (\u) {};
\end{tikzpicture}
&
\begin{tikzpicture}[x=.75cm,y=.75cm]
  \bsclique
  \coordinate (mp1) at (-.55,1.35);
  \coordinate (mp2) at (0,1.53);
  \coordinate (mp3) at (.55,1.35);
  \coordinate (mp4) at (-1.85,.12);
  \coordinate (mp5) at (1.75,.25);
  \coordinate (mp6) at (1.80,-.45);
  \draw[bse] (m1)--(mp1) (m1)--(mp2) (m1)--(mp3)
    (m2)--(mp4) (m3)--(mp5) (m3)--(mp6);
  \foreach \u in {m1,m2,m3,m4,m5} \node[bsk] at (\u) {};
  \foreach \u in {mp1,mp2,mp3,mp4,mp5,mp6} \node[bsi] at (\u) {};
\end{tikzpicture}
&
\begin{tikzpicture}[x=.75cm,y=.75cm]
  \bsclique
  \coordinate (s1) at (0,1.55);
  \coordinate (s2) at (-1.80,-1.05);
  \coordinate (s3) at (1.85,.30);
  \coordinate (s4) at (1.80,-1.05);
  \draw[bse] (s1)--(m1) (s1)--(m2) (s1)--(m3)
    (s2)--(m2) (s2)--(m4) (s3)--(m3) (s4)--(m3) (s4)--(m5);
  \foreach \u in {m1,m2,m3,m4,m5} \node[bsk] at (\u) {};
  \foreach \u in {s1,s2,s3,s4} \node[bsi] at (\u) {};
\end{tikzpicture}
\\[2pt]
(a) & (b) & (c)
\end{tabular}
\caption{Examples of (a) a complete graph, (b) a block split graph, and (c) a split graph that is not a block split graph.
The black vertices form the clique $K$, and the white vertices form the independent set $I$.}\label{fig:blocksplit}
\Description{Three graphs that contain the same clique on five vertices. In (a), the graph is the complete graph on five vertices. In (b), three vertices of the clique have three, one, and two pendant neighbors, and the other two have none. In (c), four vertices outside the clique have three, two, one, and two neighbors in the clique.}
\end{figure}
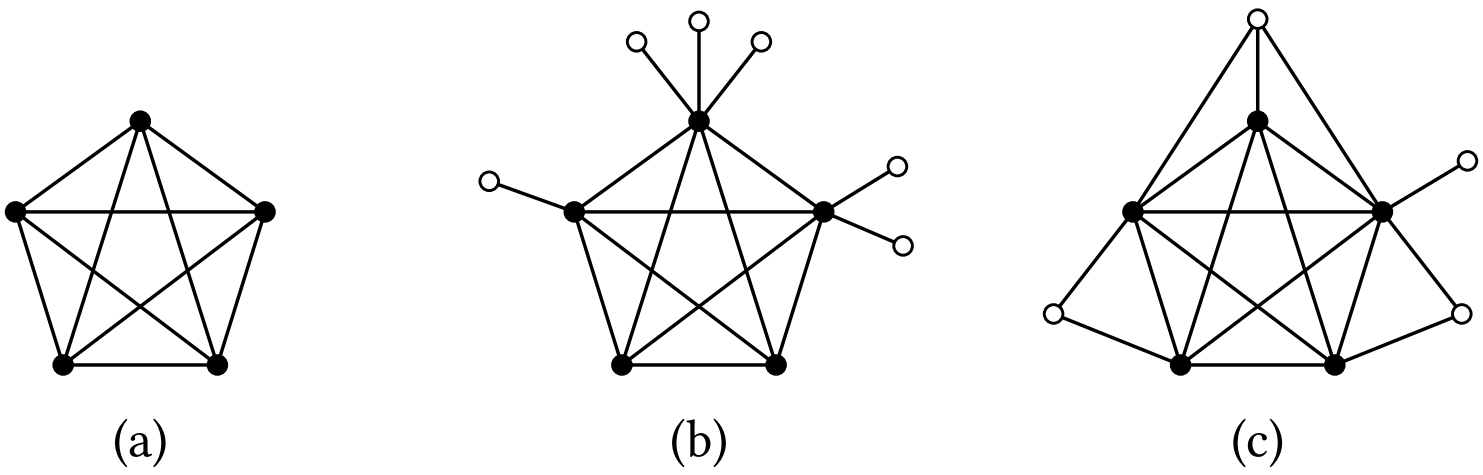

A graph is a \emph{block graph} if every block of it is a clique~\cite{Harary63}.
A graph is a \emph{split graph} if its vertex set can be partitioned into a clique $K$ and an independent set $I$~\cite{FoldesH77}.
A \emph{block split graph} $G=(K\cup I,E)$ is a graph that is both a block graph and a split graph.
For a connected block split graph, we choose a split partition $(K,I)$ in which $K$ is a maximum clique. Then, each vertex in $I$ is adjacent to exactly one vertex in $K$. Indeed, if a vertex in $I$ had at least two neighbors in $K$, then it would belong to the same block as $K$. Since every block of a block graph is a clique, this block would be a clique larger than $K$, a contradiction. Moreover, since $G$ is connected, every vertex in $I$ has at least one neighbor in $K$. We call each vertex in $I$ which is adjacent to only one vertex in $K$ a \emph{pendant vertex}. For $v\in K$, we denote by $p(v)=|N(v)\cap I|$ the number of pendant vertices adjacent to $v$. Let $Z=\{v\in K \mid N_G(v) \cap (V\setminus K)=\emptyset \}$ be the set of vertices in $K$ that have no pendant vertices in $G$, and let $z=|Z|$.
\Cref{fig:blocksplit} shows examples of a complete graph, a block split graph, and a split graph.
For example, for the block split graph in \Cref{fig:blocksplit}(b), $z=2$ because two vertices belonging to the clique have no pendant vertices and each of the other three vertices has at least one pendant vertex.

\subsubsection{Graph parameters}
For a graph $G=(V,E)$, a set $S\subseteq V$ is called a \emph{vertex cover} if $u\in S$ or $v\in S$ for every $\{u,v\}\in E$. The \emph{vertex cover number} of $G$, denoted by $\tau(G)$, is the size of a minimum vertex cover in $G$.

We use the standard definitions of treewidth and pathwidth~\cite{ParameterizedAlgorithms}.
A \emph{tree decomposition} of a graph $G$ is a tree in which each node is associated with a subset of $V(G)$, called a \emph{bag}.
It must satisfy the following three conditions.
\begin{enumerate}
\item Every vertex of $G$ belongs to some bag.
\item For every edge of $G$, some bag contains both of its endpoints.
\item For every vertex of $G$, the nodes whose bags contain it induce a connected subtree.
\end{enumerate}
The width of a tree decomposition is the maximum size of a bag minus one.
The \emph{treewidth} $\tw(G)$ of $G$ is the minimum width over all tree decompositions of $G$.
A \emph{path decomposition} is a tree decomposition whose tree is a path, and
the \emph{pathwidth} $\pw(G)$ of $G$ is the minimum width over all path decompositions of $G$.
By definition, $\tw(G)\le\pw(G)$.

A graph is \emph{$d$-degenerate} if every subgraph of it has a vertex of degree at most $d$~\cite{LickW70}.
Note that every subgraph of a $d$-degenerate graph is also $d$-degenerate.
A graph $G$ is $d$-degenerate if and only if there is a bijection $\pi\colon V(G)\to\{1,\ldots,|V(G)|\}$ such that every vertex $u$ has at most $d$ neighbors $v$ with $\pi(u)<\pi(v)$.
The \emph{girth} of a graph is the length of a shortest cycle in it, and the girth of a forest is defined to be infinite.

\subsection{Fractional hedonic games}
In general, an FHG is given by a weighted directed graph $G=(V,E,w)$, and the weights express the preferences of the agents.
A \emph{coalition structure} is a partition $\C$ of $V$, and each set $C\in\C$ is called a \emph{coalition}.
Coalitions are nonempty, and their induced subgraphs need not be connected.
The coalition structure $\mathcal{C} = \{V\}$ is called the \emph{grand coalition}.
For a vertex $v$ in a coalition $C$, the \emph{utility} $U(v,C)$ of $v$ is obtained by adding $w_{vu}$ for all neighbors $u$ of $v$ in $C$ and dividing the result by $|C|$, that is,
\begin{align*}
    U(v,C)=\frac{\sum_{u\in N_{G[C]}(v)}w_{vu}}{|C|}.
\end{align*}
The \emph{social welfare} $\sw(C)$ of a coalition $C\in\C$ is the total utility of its members. Similarly, the social welfare $\sw(\C)$ of $\C$ is the total utility of all vertices of $G$:
\begin{align*}
    &\sw(C)=\sum_{v\in C}U(v,C),\\
    &\sw(\C)=\sum_{C\in \C}\sw(C)=\sum_{C\in \C}\sum_{v\in C}U(v,C).
\end{align*}

In this paper, we consider only \emph{simple symmetric} FHGs. Such a game is defined by an undirected graph $G=(V,E)$ without edge weights; that is, $w_{uv}=w_{vu}=1$ for every edge $\{u,v\}\in E$.

A coalition structure $\C^*$ that maximizes social welfare is called a \emph{socially optimal coalition structure}. In the rest of this paper, we simply call it an \emph{optimal coalition structure}.
The following facts are known for simple symmetric FHGs.
\begin{proposition}[\cite{Bilo2018}]\label{prop:Bilo}
For any coalition $C\subseteq V$, $\sw(C)=2|E(C)|/|C|$.
\end{proposition}

\begin{proposition}\label{prop:clique}
Let $C$ be a coalition of size $k$. If $C$ forms a clique, then $\sw(C)=k-1$. If $C$ forms a star, then $\sw(C)=2(k-1)/k$.
\end{proposition}
\Cref{prop:clique} follows directly from \Cref{prop:Bilo}, since a clique of size $k$ has $k(k-1)/2$ edges and a star with $k$ vertices has $k-1$ edges.

\begin{proposition}[{\cite{Bilo2018}}]\label{prop:Bilo:vc}
For any graph $G$, $\sw(\C^*)\le \min\{n-1,2\vc(G)\}$, where $\vc(G)$ is the vertex cover number of $G$.
\end{proposition}

\begin{proposition}
\label{prop:degenerate}
Let $d$ be a positive integer, and let $C\subseteq V$ be a nonempty coalition such that $G[C]$ is $d$-degenerate. Then $|E(C)|<d|C|$, and hence $\sw(C)<2d$.
\end{proposition}
\begin{proof}
If $|C|\ge d$, then $|E(C)|\le d|C|-d(d+1)/2<d|C|$ by a result of Lick and White~\cite[Proposition~3]{LickW70}. If $|C|<d$, then $|E(C)|\le|C|(|C|-1)/2<d|C|$. By \Cref{prop:Bilo}, we have $\sw(C)=2|E(C)|/|C|<2d$.
\end{proof}

\subsection{Nash stability}
Let $\C$ be a coalition structure, and let $v$ be a vertex in a coalition $C\in\C$.
We say that $v$ is \emph{stable} in $\C$ if $v$ cannot increase its utility by leaving $C$ and joining a coalition $C'\in(\C\setminus\{C\})\cup\{\emptyset\}$, that is, if $U(v,C'\cup\{v\})\le U(v,C)$ for every such $C'$.
Here, joining $\emptyset$ means forming a singleton coalition.
A coalition structure $\C$ is \emph{Nash stable} (or simply \emph{stable}) if every vertex is stable in $\C$.

For example, in the coalition structure in \Cref{fig:stability1}, the utility of $v$ is $U(v,C_1)=1/2$. However, $v$ can increase its utility to $U(v,C_2\cup \{v\})=2/3>1/2$ by deviating from $C_1$ to $C_2$. Thus, this coalition structure is not stable.
On the other hand, the coalition structure in \Cref{fig:stability2} is a Nash stable coalition structure because no vertex increases its utility by deviating to another coalition.

\begin{figure}[tb]
\begin{tabular}{@{}c@{\hspace{0.04\textwidth}}c@{}}
\begin{minipage}{0.48\hsize}
\centering
\resizebox{0.75\hsize}{!}{%
\begin{tikzpicture}[
  x=1cm,y=1cm,font=\small,
  bsv/.style={circle,draw=black,fill=white,line width=.55pt,
    minimum size=3.7pt,inner sep=0pt},
  bse/.style={draw=black,line width=.65pt,line cap=round},
  bsc/.style={draw=blue!55!black,fill=blue!5,
    line width=.45pt,dash pattern=on 2.1pt off 1.5pt}
]
  \draw[bsc] (0,1.04) ellipse[x radius=.77,y radius=.71];
  \draw[bsc] (-1.49,-.04) ellipse[x radius=.63,y radius=.36];
  \draw[bsc] (1.41,-.06) ellipse[x radius=.72,y radius=.53];
  \draw[bsc] (0,-1.50) ellipse[x radius=.98,y radius=.31];

  \coordinate (k1) at (0,.65);
  \coordinate (k2) at (-1.10,-.15);
  \coordinate (k3) at (1.10,-.15);
  \coordinate (k4) at (-.68,-1.50);
  \coordinate (k5) at (.68,-1.50);
  \coordinate (p1) at (-.55,1.35);
  \coordinate (p2) at (0,1.53);
  \coordinate (p3) at (.55,1.35);
  \coordinate (p4) at (-1.85,.12);
  \coordinate (p5) at (1.75,.25);
  \coordinate (p6) at (1.80,-.45);
  \foreach \i in {1,...,5}{
    \foreach \j in {1,...,5}{
      \ifnum\i<\j\relax \draw[bse] (k\i)--(k\j);\fi
    }
  }
  \draw[bse] (k1)--(p1) (k1)--(p2) (k1)--(p3)
    (k2)--(p4) (k3)--(p5) (k3)--(p6);
  \foreach \u in {k1,k2,k3,k4,k5,p1,p2,p3,p4,p5,p6}
    \node[bsv] at (\u) {};
  \node[anchor=north east,inner sep=1pt] at (-1.0,0.2) {$v$};
  \node[anchor=north,inner sep=2pt] at (-1.63,-.42) {$C_1$};
  \node[anchor=north,inner sep=2pt] at (-.70,-1.82) {$C_2$};
\end{tikzpicture}
}
\caption{An example of an unstable coalition structure.}\label{fig:stability1}
\Description{A block split graph partitioned into coalitions. The distinguished clique vertex v can move from coalition C1 to C2 and increase its utility from one half to two thirds.}
\end{minipage}&
\begin{minipage}{0.48\hsize}
\centering
\resizebox{0.70\hsize}{!}{%
\begin{tikzpicture}[
  x=1cm,y=1cm,
  bsv/.style={circle,draw=black,fill=white,line width=.55pt,
    minimum size=3.7pt,inner sep=0pt},
  bse/.style={draw=black,line width=.65pt,line cap=round},
  bsc/.style={draw=blue!55!black,fill=blue!5,
    line width=.45pt,dash pattern=on 2.1pt off 1.5pt}
]
  \draw[bsc] (-1.06,1.01) ellipse[x radius=.66,y radius=.57];
  \begin{scope}[shift={(1.025,1.025)},rotate=45]
    \draw[bsc] (0,0) ellipse[x radius=.69,y radius=.31];
  \end{scope}
  \begin{scope}[shift={(-1.025,-1.025)},rotate=45]
    \draw[bsc] (0,0) ellipse[x radius=.69,y radius=.31];
  \end{scope}
  \begin{scope}[shift={(1.025,-1.025)},rotate=-45]
    \draw[bsc] (0,0) ellipse[x radius=.69,y radius=.31];
  \end{scope}

  \coordinate (k1) at (-.70,.70);
  \coordinate (k2) at (.70,.70);
  \coordinate (k3) at (-.70,-.70);
  \coordinate (k4) at (.70,-.70);
  \coordinate (p1) at (-1.02,1.35);
  \coordinate (p2) at (-1.45,.90);
  \coordinate (p3) at (1.35,1.35);
  \coordinate (p4) at (-1.35,-1.35);
  \coordinate (p5) at (1.35,-1.35);
  \foreach \i in {1,...,4}{
    \foreach \j in {1,...,4}{
      \ifnum\i<\j\relax \draw[bse] (k\i)--(k\j);\fi
    }
  }
  \draw[bse] (k1)--(p1) (k1)--(p2) (k2)--(p3)
    (k3)--(p4) (k4)--(p5);
  \foreach \u in {k1,k2,k3,k4,p1,p2,p3,p4,p5}
    \node[bsv] at (\u) {};
\end{tikzpicture}
}
\caption{An example of a Nash stable coalition structure.}\label{fig:stability2}
\Description{A clique on four vertices with pendant counts (2,1,1,1). Each clique vertex forms a star coalition with all of its pendant neighbors. This partition is Nash stable.}
\end{minipage}
\end{tabular}
\end{figure}

If every edge has a positive weight, the grand coalition $\mathcal{C}=\{V\}$ is Nash stable, and thus a Nash stable coalition structure always exists.

Since we consider simple symmetric fractional hedonic games, a vertex $v$ in a coalition $C$ has utility $U(v,C)=|N(v)\cap C|/|C|$. We use the following facts on Nash stable coalition structures.

\begin{observation}\label{obs:positive}
In every Nash stable coalition structure, every non-isolated vertex has positive utility.
\end{observation}

\begin{lemma}[{\cite[Lemma~1]{KaklamanisKPP21}}]\label{lem:lower:twins}
Let $\C$ be a Nash stable coalition structure of a graph $G$.
If two vertices $u$ and $v$ of $G$ satisfy $N[u]=N[v]$, then they belong to the same coalition of $\C$.
\end{lemma}

\begin{lemma}\label{lem:pair}
Let $\C$ be a Nash stable coalition structure of a graph $G$, let $u$ and $v$ be two vertices of $G$, and let $Q$ be a set of vertices such that $N(q)=\{u,v\}$ for every $q\in Q$. Let $C_u$ and $C_v$ be the coalitions in $\C$ containing $u$ and $v$, respectively. Then $Q\subseteq C_u\cup C_v$, and both $C_u$ and $C_v$ have size at least $|Q|/2$. Moreover, if $|C_u|\ge|C_v|+2$, then $Q\subseteq C_v$.
\end{lemma}
\begin{proof}
Note that $Q\cap\{u,v\}=\emptyset$, since no vertex is adjacent to itself. By \Cref{obs:positive}, every vertex $q\in Q$ has positive utility. Since $N(q)=\{u,v\}$, the coalition containing $q$ contains $u$ or $v$, that is, it is $C_u$ or $C_v$. Thus, $Q\subseteq C_u\cup C_v$.

Suppose that $|C_u|\ge|C_v|+2$. Then $C_u\ne C_v$, and hence $v\notin C_u$. Thus, a vertex $q\in Q\cap C_u$ has exactly one neighbor in $C_u$, namely $u$, and hence $U(q,C_u)=1/|C_u|$. On the other hand, by moving to $C_v$, the vertex $q$ obtains utility $U(q,C_v\cup\{q\})=1/(|C_v|+1)$, which is greater than $1/|C_u|$ since $|C_v|+1<|C_u|$. Since $\C$ is Nash stable, no vertex in $Q$ belongs to $C_u$, and hence $Q\subseteq C_v$. In particular, $C_v$ contains the $|Q|+1$ vertices in $Q\cup\{v\}$, and hence $|C_u|>|C_v|\ge|Q|+1$. By symmetry, if $|C_v|\ge|C_u|+2$, then $Q\subseteq C_u$ and $|C_v|>|C_u|\ge|Q|+1$.

In the remaining case, $C_u=C_v$, or $C_u$ and $C_v$ differ in size by at most one. If $C_u=C_v$, then this coalition contains the $|Q|+2$ vertices in $Q\cup\{u,v\}$, and hence $|C_u|=|C_v|\ge|Q|+2$. Otherwise, $C_u$ and $C_v$ are disjoint, and hence $|C_u|+|C_v|\ge|Q\cup\{u,v\}|=|Q|+2$. Since $|C_u|$ and $|C_v|$ differ by at most one, each of them is at least $(|Q|+2-1)/2=(|Q|+1)/2$. Thus, in every case, both $C_u$ and $C_v$ have size at least $|Q|/2$.
\end{proof}

\subsection{Price of stability}\label{subsec:PoS}
Let $G$ be a graph with at least one edge. We write $\NE(G)$ for the family of coalition structures of $G$ that are Nash stable. This family is nonempty, since the grand coalition is Nash stable.
Following Bil\`o et al.~\cite{Bilo2018}, we define the \emph{price of stability} of $G$ as the maximum social welfare divided by the largest social welfare attained by a Nash stable coalition structure. Formally,
\[
\PoS(G)=\min_{\C\in\NE(G)}\frac{\sw(\C^*)}{\sw(\C)}.
\]
By \Cref{obs:positive}, every Nash stable coalition structure of $G$ has positive social welfare, and hence this ratio is well defined.
Equivalently, we have
\[
\PoS(G)=\frac{\sw(\C^*)}{\max_{\C\in\NE(G)}\sw(\C)}.
\]
For a graph $G$ having no edge,
we define $\PoS(G)=1$ by convention.

We show a basic observation used throughout the paper.
\begin{lemma}\label{lem:connected}
For every graph $G$, there exists an optimal coalition structure in which every coalition induces a connected subgraph of $G$.
\end{lemma}

\begin{proof}
Let $C$ be a coalition, and let $C_1,\ldots,C_r$ be the vertex sets of the connected components of $G[C]$. Replacing $C$ by $C_1,\ldots,C_r$ does not decrease the social welfare: the number of neighbors of each vertex within its coalition remains unchanged, while the size of its coalition does not increase. Applying this operation to every disconnected coalition of an optimal coalition structure gives the desired optimal coalition structure.
\end{proof}

We then have the following.

\begin{lemma}\label{lem:disconnected}
For a graph $G=(V,E)$, let  $C_1, C_2, \ldots, C_k$ be the connected components of $G$. Let $J=\{i:|C_i|\ge2\}$. If $\PoS(G[C_i])\le\alpha_i$ for each $i\in J$, then $\PoS(G)\le\max_{i\in J}\alpha_i$.
\end{lemma}

\begin{proof}
If $G$ is connected, the claim is trivial. Otherwise, for each $i$, let $\C^*_i$ be an optimal coalition structure of $G[C_i]$, and let $\tilde{\C}_i$ be a Nash stable coalition structure of $G[C_i]$ with the maximum social welfare among all Nash stable ones.

By \Cref{lem:connected}, there exists an optimal coalition structure of $G$ in which every coalition induces a connected subgraph. Hence, every coalition is contained in one of the connected components $C_1,\ldots,C_k$. It follows that $\C^*=\bigcup_{i=1}^k \C^*_i$ is an optimal coalition structure of $G$, and therefore
$\sw(\C^*)=\sum_{i=1}^k \sw(\C^*_i).$
On the other hand, let $\tilde{\C}=\bigcup_{i=1}^k \tilde{\C}_i.$
Then $\tilde{\C}$ is Nash stable in $G$. Indeed, no deviation within a component occurs since each $\tilde{\C}_i$ is Nash stable in $G[C_i]$. Moreover, a deviation to a coalition in another component gives utility zero.

Since $\PoS(G[C_i])\le\alpha_i$ for every $i\in J$, we have $\sw(\C^*_i)\le \alpha_i\sw(\tilde{\C}_i).$
For $i\notin J$, both $\sw(\C^*_i)$ and $\sw(\tilde{\C}_i)$ are zero. Therefore,
\begin{align*}
\PoS(G)
&\le \frac{\sw(\C^*)}{\sw(\tilde{\C})} =\frac{\sum_i \sw(\C^*_i)}
        {\sum_i \sw(\tilde{\C}_i)}\le
\frac{\sum_{i\in J}\alpha_i\sw(\tilde{\C}_i)}
     {\sum_{i\in J}\sw(\tilde{\C}_i)}
\le \max_{i\in J}\alpha_i.
\end{align*}

\end{proof}

By \Cref{lem:disconnected}, we may restrict our attention to connected graphs when we prove an upper bound on $\PoS(G)$.
Indeed, for each graph class considered in \Cref{sec:gemeral,sec:split,sec:blocksplit}, every connected component of a graph in the class also belongs to the class.
Moreover, our upper bounds on $\PoS(G)$ do not increase when $G$ is replaced by one of its connected components, since such a component has at most $n$ vertices and vertex cover number at most $\vc(G)$.
Since our lower bounds are also given by connected graphs, we assume in \Cref{sec:gemeral,sec:split,sec:blocksplit} that $G$ is connected and has at least one edge.

Finally, we determine the PoS of trees, complete graphs, and graphs with at most three vertices.

\begin{proposition}\label{prop:pos:1}
If $G$ is a tree or a complete graph, or if $G$ has
at most three vertices, then $\PoS(G)=1$.
\end{proposition}

\begin{proof}
If $n=1$, the claim holds by convention.
We therefore assume $n\ge2$.
The claim for trees follows from \cite[Theorem~12]{Bilo2018}.

If $G$ is a complete graph, then
$\sw(\{V\})=n-1$ by \Cref{prop:clique}.
Since $\sw(\C^*)\le n-1$ by \Cref{prop:Bilo:vc},
the grand coalition is optimal.
It is also Nash stable, and hence $\PoS(G)=1$.

Finally, every connected graph with two or three vertices
is a tree or a triangle.
The remaining case follows from \Cref{lem:disconnected} and the preceding cases.
\end{proof}

\section{General graphs}\label{sec:gemeral}
In this section, we give an upper bound on $\PoS(G)$ for every graph $G$. This upper bound is used for split graphs in \Cref{sec:split}. We also show that this upper bound is tight up to a constant factor, even for planar graphs of treewidth and pathwidth two.

\begin{theorem}\label{thm:pos:general}
For any graph $G$ with at least four vertices and at least one edge, $\PoS(G)\le \min\{\frac{n}{4}, \vc(G)\}$.
\end{theorem}

\begin{proof}
Let $G=(V,E)$ be a graph.
By \Cref{lem:connected}, we choose an optimal coalition structure  $\C^*$ whose coalitions are connected.
If $\C^*$ is Nash stable, then $\PoS(G)=1$ and the claimed bound holds.
Assume otherwise.
Let $k=|\C^*|$, and let $b$ be the number of edges joining distinct coalitions.
Since $G$ is connected, $b\ge k-1$.
For every coalition $C\in\C^*$, we have
\[
\frac{4|E(C)|}{|C|}\le|E(C)|+1.
\]
Indeed, if $|C|=1$ or $|C|\ge4$, then even $4|E(C)|/|C|\le|E(C)|$ holds, since $|E(C)|=0$ in the former case and $4/|C|\le1$ in the latter case.
If $|C|\in\{2,3\}$, then the inequality is equivalent to $|E(C)|\le1$ for $|C|=2$ and to $|E(C)|\le3$ for $|C|=3$, which follows from $|E(C)|\le\binom{|C|}{2}$.
Then we have
\begin{align*}
\sw(\C^*)&=\sum_{C\in\C^*}\frac{2|E(C)|}{|C|} \le \frac12\sum_{C\in\C^*}\bigl(|E(C)|+1\bigr) = \frac{|E|-b+k}{2}.
\end{align*}

If some coalition has size one or at least four, then its term $|E(C)|+1$
can be replaced by $|E(C)|$, giving $\sw(\C^*)\le(|E|-b+k-1)/2\le |E|/2$.
Otherwise, every coalition in $\C^*$ has size two or three.
Since $\C^*$ is not Nash stable, there are a vertex $v$, the coalition $C\in\C^*$ containing $v$, and a coalition $C'\in(\C^*\setminus\{C\})\cup\{\emptyset\}$ such that $U(v,C'\cup\{v\})>U(v,C)$.
Since $C$ is connected and $2\le|C|\le3$, the vertex $v$ has a neighbor in $C$, and hence $U(v,C)\ge1/|C|\ge1/3$.
Thus, $U(v,C'\cup\{v\})>0$, and hence $C'\ne\emptyset$ and thus $|C'|$ is 2 or 3.
Let $d=|N(v)\cap C'|$.
Then $1/3<U(v,C'\cup\{v\})=d/(|C'|+1)\le d/3$, and hence $d\ge2$.
That is, at least two edges join $C$ and $C'$.
Now, let $H$ be the graph whose vertices are the coalitions in $\C^*$, where two coalitions are adjacent if some edge of $G$ joins them.
Since $G$ is connected, so is $H$, and hence $H$ has at least $k-1$ edges.
Each edge of $H$ corresponds to at least one of the $b$ edges of $G$ joining distinct coalitions, and the edge $CC'$ of $H$ corresponds to at least two of them.
Therefore, $b\ge(k-1)+1=k$, and again $\sw(\C^*)\le(|E|-b+k)/2\le|E|/2$.

The grand coalition is Nash stable and
$\sw(\{V\}) = 2|E|/|V|$.
Therefore, we obtain
\begin{align}
\PoS(G)&=\frac{\sw(\C^*)}{\max_{\C\in\NE(G)}\sw(\C)} \nonumber\\
&\le \frac{|E|/2}{2|E|/|V|}=\frac n4.
\label{eq:pos:general:n}
\end{align}

Next, let $S$ be a minimum vertex cover of $G$.
For each coalition $C\in\C^*$, every edge in $E(C)$ has an endpoint in $S\cap C$, and hence $|E(C)|\le|S\cap C|(|C|-1)$.
Since $|C|\le n$, we obtain
\begin{align*}
\sw(\C^*)&=\sum_{C\in\C^*}\frac{2|E(C)|}{|C|} \le 2\sum_{C\in\C^*}|S\cap C|\left(1-\frac1{|C|}\right)
\le \frac{2(n-1)}n\vc(G).
\end{align*}

Similarly to~\eqref{eq:pos:general:n}, using $|E|\ge n-1$, we obtain
\begin{align}\label{eq:pos:general:vc}
    \PoS(G)\le\frac{2\vc(G)(n-1)/n}{2(n-1)/n}=\vc(G).
\end{align}
Combining~\eqref{eq:pos:general:n} and~\eqref{eq:pos:general:vc}, we have $\PoS(G)\le \min\{\frac{n}{4}, \vc(G)\}$.
\end{proof}

Next, we show that the upper bound in \Cref{thm:pos:general} is tight up to a constant factor, even for $2$-trees of pathwidth two.
In contrast to \Cref{thm:pos:general}, this implies that the treewidth and pathwidth cannot bound the PoS.

\begin{theorem}\label{thm:pos:2tree}
For every even integer $k\ge4$, there exists a $2$-tree $G$ with $n=81k+4$ vertices such that $G$ is $2$-degenerate, $\tw(G)=\pw(G)=2$, and $\PoS(G)>(n-4)/2592$.
\end{theorem}

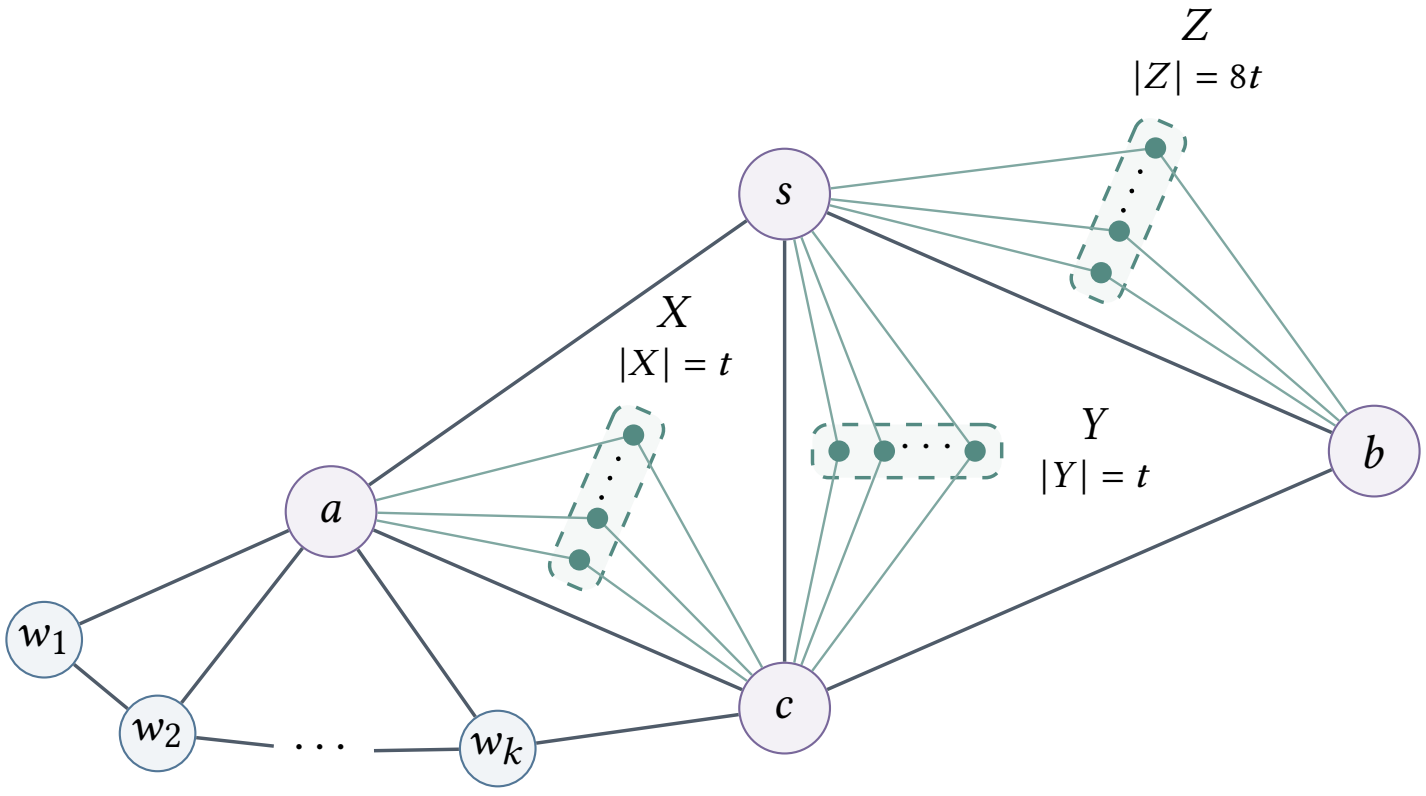
\begin{figure}[tbp]
\centering
\begin{tikzpicture}[
  font=\small,
  terminal/.style={circle,draw=lbhub,fill=lbhub!9,inner sep=0pt,minimum size=6mm},
  member/.style={circle,fill=lbind,draw=lbind,inner sep=0pt,minimum size=3.6pt},
  pathvertex/.style={circle,draw=lbclique,fill=lbclique!8,inner sep=0pt,minimum size=5mm},
  edge/.style={draw=lbink!80,line width=.65pt},
  fan/.style={draw=lbind!75,line width=.45pt},
  setbox/.style={lbset,draw=lbind,dashed,fill=lbind!6,inner sep=5pt},
  setlabel/.style={align=center,inner sep=1pt,text=black}
]
  \node[terminal] (a) at (-3.0,1.30) {$a$};
  \node[terminal] (c) at (0,0) {$c$};
  \node[terminal] (s) at (0,3.40) {$s$};
  \node[terminal] (b) at (3.9,1.70) {$b$};
  \coordinate (mx) at ($(a)!.5!(c)$);
  \coordinate (my) at ($(c)!.5!(s)$);
  \coordinate (mz) at ($(s)!.5!(b)$);
  \foreach \k/\d in {1/.36,2/.66,3/1.26}{
    \coordinate (x\k) at ($(mx)!\d cm!90:(c)$);
    \coordinate (y\k) at ($(my)!\d cm!-90:(s)$);
    \coordinate (z\k) at ($(mz)!\d cm!90:(b)$);
  }
  \begin{scope}[on background layer]
    \foreach \v in {x,y,z}{
      \path let \p1=($(\v3)-(\v1)$), \n1={atan2(\y1,\x1)} in
        node[setbox,rotate fit=\n1,fit=(\v1)(\v3)] {};
    }
  \end{scope}
  \draw[edge] (a)--(c)--(s)--(a) (c)--(b)--(s);
  \foreach \k in {1,2,3}{
    \draw[fan] (a)--(x\k)--(c) (c)--(y\k)--(s) (s)--(z\k)--(b);
    \node[member] at (x\k) {};
    \node[member] at (y\k) {};
    \node[member] at (z\k) {};
  }
  \foreach \v/\e/\r/\o in {x/mx/c/90,y/my/s/-90,z/mz/b/90}{
    \path let \p1=($(\v3)-(\v1)$), \n1={atan2(\y1,\x1)} in
      node[rotate=\n1,font=\footnotesize,inner sep=0pt,text=black]
        at ($(\e)!.96cm!\o:(\r)$) {$\cdots$};
  }
  \node[setlabel] at ($(mx)!1.95cm!90:(c)$) {$X$\\[-2pt]{\scriptsize$|X|=t$}};
  \node[setlabel] at ($(my)!2.05cm!-90:(s)$) {$Y$\\[-2pt]{\scriptsize$|Y|=t$}};
  \node[setlabel] at ($(mz)!1.95cm!90:(b)$) {$Z$\\[-2pt]{\scriptsize$|Z|=8t$}};
  \node[pathvertex] (wk) at ($(mx)!1.00cm!-90:(c)$) {$w_k$};
  \node (dots) at ($(wk)+(-1.15,-.02)$) {$\cdots$};
  \node[pathvertex] (w2) at ($(wk)+(-2.25,.10)$) {$w_2$};
  \node[pathvertex] (w1) at ($(wk)+(-3.00,.72)$) {$w_1$};
  \draw[edge] (w1)--(w2)--(dots)--(wk)--(c);
  \foreach \pathnode in {w1,w2,wk}\draw[edge] (a)--(\pathnode);
\end{tikzpicture}
\caption{The $2$-tree $G$ in the proof of \Cref{thm:pos:2tree}. The dashed boxes represent the independent sets $X$, $Y$, and $Z$, and the ellipsis in each box indicates omitted vertices. Every vertex in $X$ is adjacent to exactly $a$ and $c$, every vertex in $Y$ to exactly $c$ and $s$, and every vertex in $Z$ to exactly $s$ and $b$. Every vertex of the path $W$ is adjacent to $a$, and $w_k$ is also adjacent to $c$.}
\label{fig:pos:2tree}
\Description{Two triangles, a c s and c s b, share the edge c s. Three independent sets X, Y, and Z are drawn as dashed boxes, each containing several vertices. Every vertex of X is adjacent to a and c, every vertex of Y to c and s, and every vertex of Z to s and b. The sets X and Y have t vertices each, and Z has 8t vertices. A path attaches to a by every vertex and to c by its final vertex only.}
\end{figure}

\begin{proof}
Let $t=8k$. We construct a $2$-tree $G$ as follows (see \Cref{fig:pos:2tree}). First, we take two triangles $acs$ and $csb$ sharing the edge $cs$. Next, we add a set $X$ of $t$ vertices on $ac$, a set $Y$ of $t$ vertices on $cs$, and a set $Z$ of $8t$ vertices on $sb$. Finally, we add a vertex $w_k$ on $ac$ and, for $i=k-1,\ldots,1$ in this order, a vertex $w_i$ on $aw_{i+1}$. Thus, $W=(w_1,\ldots,w_k)$ is a path, and $a$ is adjacent to every vertex of $W$. The graph $G$ has $n=4+|X|+|Y|+|Z|+|W|=4+10t+k=81k+4$ vertices.

Since no vertex is added on an edge incident to a vertex in $X\cup Y\cup Z$, we have $N(x)=\{a,c\}$, $N(y)=\{c,s\}$, and $N(z)=\{s,b\}$ for every $x\in X$, $y\in Y$, and $z\in Z$. Moreover, $N(a)=\{c,s\}\cup X\cup W$ and $N(c)=\{a,s,b,w_k\}\cup X\cup Y$. Every vertex of $W$ has degree at most three, since $w_k$ is adjacent to $a$, $c$, and $w_{k-1}$, and $w_i$ with $i<k$ is adjacent to $a$ and to at most two vertices of $W$.

The following bags in this order form a path decomposition of $G$:
\[
\begin{gathered}
 \{a,w_i,w_{i+1}\}\ (i=1,\ldots,k-1),\quad \{a,c,w_k\},\quad \{a,c,x\}\ (x\in X),\quad \{a,c,s\},\\
 \{c,s,y\}\ (y\in Y),\quad \{c,s,b\},\quad \{s,b,z\}\ (z\in Z).
\end{gathered}
\]
Indeed, every edge is contained in some bag. The edges incident to a vertex of $W$ are contained in the bags $\{a,w_i,w_{i+1}\}$ and $\{a,c,w_k\}$, and the edges incident to a vertex in $X\cup Y\cup Z$ are contained in the bag of that vertex. The remaining edges $ac$, $as$, $cs$, $cb$, and $sb$ are contained in $\{a,c,s\}$ or $\{c,s,b\}$. Moreover, $a$ appears in the bags from the first one to $\{a,c,s\}$, $c$ from $\{a,c,w_k\}$ to $\{c,s,b\}$, $s$ from $\{a,c,s\}$ to the last one, and $b$ from $\{c,s,b\}$ to the last one. Every other vertex appears in one bag or in two consecutive bags. Thus, $\pw(G)\le2$. Since $G$ contains a triangle, we have $\tw(G)\ge2$, and hence $\tw(G)=\pw(G)=2$. Moreover, if we order the vertices as $w_1,w_2,\ldots,w_k$, the vertices in $Z$, $Y$, and $X$, and $b$, $s$, $c$, $a$, then every vertex has at most two neighbors that come after it. Hence, $G$ is $2$-degenerate.

Let $\C$ be a Nash stable coalition structure of $G$, and let $A$, $C$, $S$, and $B$ be the coalitions in $\C$ containing $a$, $c$, $s$, and $b$, respectively. Note that some of these coalitions may coincide. By \Cref{lem:pair} applied to $X$, $Y$, and $Z$, we have
\[
X\subseteq A\cup C,\quad Y\subseteq C\cup S,\quad Z\subseteq S\cup B,\quad |A|,|C|\ge t/2=4k,\quad\text{and}\quad |S|,|B|\ge|Z|/2=4t.
\]
Hence, every vertex not in $W$ belongs to $A\cup C\cup S\cup B$, and every coalition other than $A$, $C$, $S$, and $B$ is a subset of $W$. We show that every vertex of $W$ also belongs to $A\cup C\cup S\cup B$. In the following, we use $k\ge4$ and $t=8k\ge32$.

First, suppose that some, but not all, vertices of $W$ belong to $A\cup C\cup S\cup B$. Then $W$ has two consecutive vertices $u$ and $v$ such that $u$ belongs to some $D\in\{A,C,S,B\}$ and $v$ belongs to a coalition $D'\subseteq W$. Since $u$ has degree at most three and $|D|\ge4k$, we have $U(u,D)\le3/(4k)$. On the other hand, since $u$ is adjacent to $v\in D'$ and $|D'|\le k$, the vertex $u$ obtains utility at least $1/(k+1)$ by moving to $D'$. Since $3/(4k)<1/(k+1)$ for $k\ge 4$, this contradicts the stability of $\C$.

Next, suppose that no vertex of $W$ belongs to $A\cup C\cup S\cup B$. Then the coalition $D$ containing $w_1$ is a subset of $W$. Moreover, $D$ has at least two vertices, since otherwise $w_1$ would have utility $0$, which contradicts \Cref{obs:positive}. Since $a$ is adjacent to every vertex in $D$, the stability of $\C$ implies
\begin{equation}\label{eq:2tree:a}
U(a,A)\ge U(a,D\cup\{a\})=\frac{|D|}{|D|+1}\ge\frac23.
\end{equation}
Moreover, by assumption, neither $A$ nor $C$ contains a vertex of $W$. We then consider four cases.

\emph{Case~1: $A\in\{S,B\}$.} Then $|A|\ge4t$ and $N(a)\cap A\subseteq\{c,s\}\cup X$. Thus, $U(a,A)\le(t+2)/(4t)<2/3$, which contradicts~\eqref{eq:2tree:a}.

\emph{Case~2: $A\notin\{S,B\}$ and $C\in\{S,B\}$.} Then $A$ contains none of $c$, $s$, and $b$. Since $Y\subseteq C\cup S$ and $Z\subseteq S\cup B$, we have $A\subseteq\{a\}\cup X$. Thus, $c$ is adjacent to every vertex in $A$, and since $|A|\ge2$ by \Cref{obs:positive}, it obtains utility $|A|/(|A|+1)\ge2/3$ by moving to $A$. On the other hand, $N(c)\cap C\subseteq\{s,b\}\cup X\cup Y$ and $|C|\ge4t$, and hence $U(c,C)\le(2t+2)/(4t)<2/3$, a contradiction.

In the remaining cases, neither $A$ nor $C$ is $S$ or $B$. Thus, neither $A$ nor $C$ contains $s$, $b$, or a vertex in $Z\cup W$, and hence $A\cup C\subseteq\{a,c\}\cup X\cup Y$. In particular, $|C|\le2t+2\le|S|-2$, and hence $Y\subseteq C$ by \Cref{lem:pair}. Since $X\subseteq A\cup C$, we obtain $A\cup C=\{a,c\}\cup X\cup Y$.

\emph{Case~3: $A=C$.} Then $A=\{a,c\}\cup X\cup Y$ and $N(a)\cap A=\{c\}\cup X$. Thus, $U(a,A)=(t+1)/(2t+2)=1/2$, which contradicts~\eqref{eq:2tree:a}.

\emph{Case~4: $A\ne C$.} Then $A$ and $C$ form a partition of $\{a,c\}\cup X\cup Y$. In particular, $|A|+|C|=2t+2$. Since $c$ is adjacent to all other vertices in $A\cup C$, we have $U(c,C)=(|C|-1)/|C|=1-1/|C|$. On the other hand, $c$ obtains utility $1-1/(|A|+1)$ by moving to $A$. Thus, the stability of $\C$ implies $|C|\ge|A|+1$. Since $|C|-|A|=2t+2-2|A|$ is even, we obtain $|C|\ge|A|+2$. By \Cref{lem:pair} applied to $X$, this implies $X\subseteq A$. Recall also that $Y\subseteq C$. Since $A$ and $C$ form a partition of $\{a,c\}\cup X\cup Y$, it follows that $A=\{a\}\cup X$ and $C=\{c\}\cup Y$. Hence, $|A|=|C|=t+1$, which contradicts $|C|\ge|A|+2$.

Therefore, every vertex of $W$ belongs to $A\cup C\cup S\cup B$, that is, $\C$ consists of at most four coalitions. Since $G$ is $2$-degenerate, so is $G[D]$ for every coalition $D\in\C$, and hence $\sw(D)<4$ by \Cref{prop:degenerate}. Thus, every Nash stable coalition structure of $G$ has social welfare less than $16$. On the other hand, in the coalition structure consisting of the pairs $\{w_{2i-1},w_{2i}\}$ for $i=1,\ldots,k/2$ and singletons, every vertex of $W$ has utility $1/2$, and hence its social welfare is $k/2$. Therefore, $\PoS(G)>(k/2)/16=k/32=(n-4)/2592$.
\end{proof}

By \Cref{thm:pos:general,thm:pos:2tree}, the PoS on general graphs is $\Theta(n)$ in the worst case, even on $2$-trees of pathwidth two, which are planar graphs of treewidth two. Hence, the PoS cannot be bounded by any function of treewidth or pathwidth. In particular, the upper bound $\PoS(G)\le\tau(G)$ in \Cref{thm:pos:general} cannot be replaced by an upper bound of $O(\tw(G))$ or $O(\pw(G))$. In contrast, for every graph $G$ of treewidth one, that is, every forest with at least one edge, we have $\PoS(G)=1$ by \Cref{prop:pos:1} and \Cref{lem:disconnected}. Therefore, two is the smallest treewidth for which the PoS is not bounded by any constant.

\section{Split graphs}\label{sec:split}
In this section, we consider an upper bound on $\PoS(G)$ for split graphs $G$. We also show that this upper bound is tight up to a constant factor.

\begin{theorem}\label{thm:split:upper}
For any split graph $G=(K\cup I, E)$, $\PoS(G) \le 0.70711\sqrt{n}+1.2519$, where $n=|K\cup I|$.
\end{theorem}
\begin{proof}
We may assume that $G$ has at least four vertices, since otherwise $\PoS(G)=1$ by \Cref{prop:pos:1}.
Let $x=|K|$, $y=|I|$, $V=K\cup I$, and $|V|=n=x+y$.
Since $G$ is connected and has at least two vertices, every vertex in $I$ has at least one neighbor in $K$.
The grand coalition $\C=\{K\cup I\}$ is stable and the social welfare of $\C$ is as follows.
\begin{align*}
    \sw(\C)=\frac{2|E|}{|V|}\ge \frac{2\left(\binom{x}{2}+y\right)}{x+y}=\frac{x(x-1)+2y}{x+y}.
\end{align*}

Let $\C^*$ be an optimal coalition structure. By \Cref{prop:Bilo:vc} and the fact that $K$ is a vertex cover, we have $\vc(G)\le|K|=x$ and $\sw(\C^*)\le2\vc(G)\le2x$. Therefore, for $n\ge 7$,
\begin{align*}
    \PoS(G) &\le \frac{\sw(\C^*)}{\sw(\C)} \le \frac{2x}{\frac{x(x-1)+2y}{x+y}}=\frac{2nx}{x(x-1)+2(n-x)}\\
    &=\frac{2nx}{x^2-3x+2n}\le \frac{2n\sqrt{2n}}{4n-3\sqrt{2n}}=\frac{2\sqrt{2}n}{4n-3\sqrt{2n}}\sqrt{n}\\
    &\le \frac{\sqrt{2}}{2}\sqrt{n}+\frac{3\sqrt{7}}{4\sqrt{7}-3\sqrt{2}}\le \frac{\sqrt{2}}{2}\sqrt{n}+1.2519\\
    &\le 0.70711\sqrt{n}+1.2519.
\end{align*}
Note that the maximum of $2nx/(x^2-3x+2n)$ over all real numbers $x$ is attained at $x=\sqrt{2n}$. Moreover, the maximum value is $\frac{\sqrt2}{2}\sqrt n+\frac{3\sqrt n}{4\sqrt n-3\sqrt2}$, and its second term is decreasing for $n\ge7$.
When $4\le n\le 6$, \Cref{thm:pos:general} gives $\PoS(G)\le n/4\le3/2<0.70711\sqrt{n}+1.2519$.
Therefore, for any $n$, $\PoS(G)\le 0.70711\sqrt{n}+1.2519$ holds.
\end{proof}

Next, we show that the upper bound in \Cref{thm:split:upper} is tight up to a constant factor.

\begin{figure}[tb]
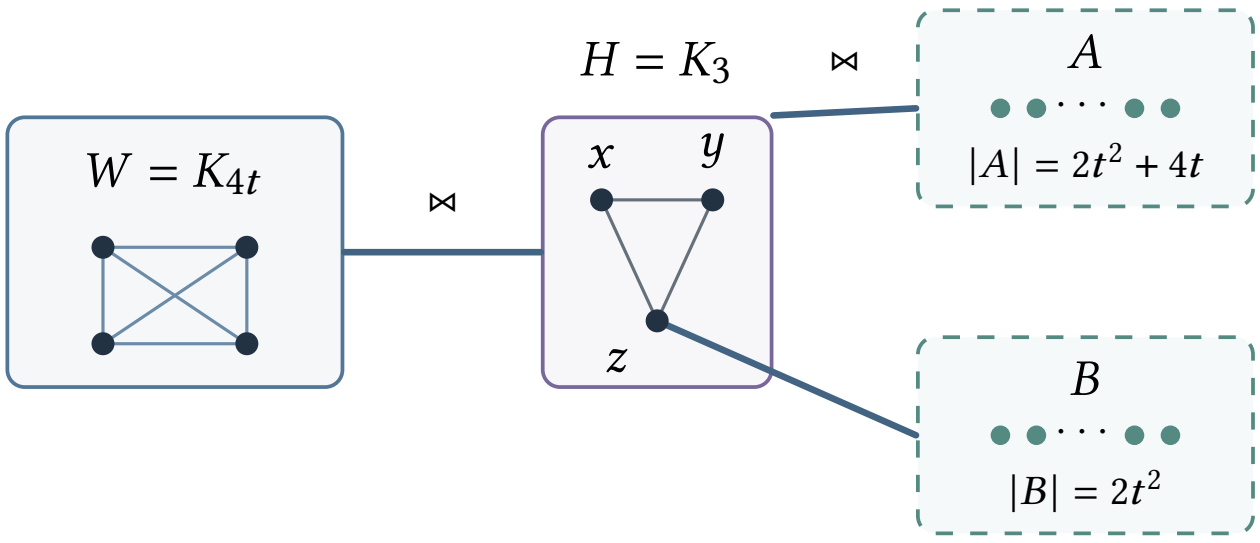

\centering
\resizebox{0.6\linewidth}{!}{\LowerBoundDiagram{split}{2t^2+4t}{2t^2}}
\caption{The split graph $G$ in the proof of \Cref{thm:split:lower}.
Each box represents a set of vertices, not a coalition.
A thick line marked with $\Join$ represents all edges between the two sets, and the thick line from $z$ to $B$ represents all edges between $z$ and $B$.
The set $W$ induces a clique.}
\label{fig:lower:construction}
\Description{A triangle H on the vertices x, y, and z is completely joined to a clique W of size 4t and to an independent set A of 2t squared plus 4t vertices, and the vertex z is also adjacent to every vertex of an independent set B of 2t squared vertices.}
\end{figure}

\begin{theorem}\label{thm:split:lower}
For every positive integer $t$, there exists a split graph $G$ with $n=4t^2+8t+3$ vertices such that
\[
\PoS(G)>\frac{\sqrt{n+1}-1}{4}.
\]
\end{theorem}
\begin{proof}
\setcounter{claim}{0}
We construct a split graph $G$ as follows (see \Cref{fig:lower:construction}). Let $H=\{x,y,z\}$ be a triangle, let $W$ be a clique of size $4t$, and let $A$ and $B$ be independent sets of size $2t^2+4t$ and $2t^2$, respectively. We add all edges between $H$ and $W$. Moreover, every vertex in $A$ is adjacent to exactly $x$, $y$, and $z$, and every vertex in $B$ is adjacent only to $z$. There are no other edges. In particular, the vertex $z$ is adjacent to all other vertices. Since $H\cup W$ is a clique and $A\cup B$ is an independent set, $G$ is a split graph. Moreover, $G$ has $n=3+4t+(2t^2+4t)+2t^2=4t^2+8t+3$ vertices.

We first show that the grand coalition is the unique Nash stable coalition structure of $G$. To this end, we use the following claim.

\begin{claim}\label{clm:split:forcing}
In every Nash stable coalition structure of $G$, all vertices in $H\cup A\cup B$ belong to the same coalition.
\end{claim}
\begin{claimproof}
Let $\C$ be a Nash stable coalition structure of $G$. Since $N[x]=N[y]=H\cup W\cup A$, the vertices $x$ and $y$ belong to the same coalition by \Cref{lem:lower:twins}. Moreover, since $G$ has no isolated vertex, every vertex has positive utility in $\C$ by \Cref{obs:positive}.

Let $Z$ be the coalition containing $z$. Since $z$ is adjacent to all other vertices, its utility is $U(z,Z)=(|Z|-1)/|Z|=1-1/|Z|$. Moreover, by moving to another coalition $D$, it obtains utility $|D|/(|D|+1)=1-1/(|D|+1)$. Thus, by the stability of $\C$, every coalition $D\ne Z$ of $\C$ satisfies
\begin{equation}\label{eq:lower:largest}
1-\frac{1}{|Z|}\ge1-\frac{1}{|D|+1},\quad\text{that is,}\quad |Z|\ge|D|+1.
\end{equation}
Suppose for contradiction that $x$ and $y$ belong to a coalition $X\ne Z$. Every vertex in $B$ is adjacent only to $z$ and has positive utility, and hence $B\subseteq Z$. A vertex $v\in A\cap Z$ has exactly one neighbor in $Z$, namely $z$, since $x,y\notin Z$. Thus, $v$ has utility $1/|Z|$. By moving to $X$, the vertex $v$ obtains utility $2/(|X|+1)$, since its neighbors in $X$ are $x$ and $y$. By~\eqref{eq:lower:largest}, we have $1/|Z|\le1/(|X|+1)<2/(|X|+1)$.
Thus, every vertex in $A\cap Z$ increases its utility by moving to $X$. Since $\C$ is Nash stable, we obtain $A\cap Z=\emptyset$.
Moreover, a vertex in $A$ has no neighbor in a coalition other than $Z$ and $X$, since its neighbors $x$, $y$, and $z$ belong to $Z\cup X$. Since every vertex in $A$ has positive utility, we obtain $A\subseteq X$, and hence $|X|\ge|A|+2$. On the other hand, $Z$ contains none of $x$, $y$, and the vertices in $A$. Thus, $Z\subseteq\{z\}\cup W\cup B$. Since $|A|=2t^2+4t=|W|+|B|$, we have $|Z|\le1+|W|+|B|=1+|A|<|X|$, which contradicts~\eqref{eq:lower:largest}.

Thus, $x$ and $y$ belong to $Z$, that is, $H\subseteq Z$. Finally, every vertex in $A\cup B$ has all its neighbors in $H$. Since its utility is positive, it has a neighbor in its coalition, and hence it also belongs to $Z$.
\end{claimproof}

Let $\C$ be a Nash stable coalition structure of $G$. By \Cref{clm:split:forcing}, all vertices in $H\cup A\cup B$ belong to the same coalition $Z$. Moreover, every vertex in $W$ has the closed neighborhood $H\cup W$. Thus, all vertices in $W$ belong to the same coalition by \Cref{lem:lower:twins}. If this coalition is $Z$, then $\C$ is the grand coalition. Otherwise, the coalition containing $W$ is disjoint from $Z\supseteq H\cup A\cup B$, and hence it is exactly $W$. Thus, $\C=\{W,Z\}$ with $Z=H\cup A\cup B$. In this case, $|Z|=3+(2t^2+4t)+2t^2=4t^2+4t+3$, and the neighbors of $x$ in $Z$ are $y$, $z$, and the vertices in $A$. Thus, we have
\[
U(x,Z)=\frac{2t^2+4t+2}{4t^2+4t+3}<\frac34,
\]
where the inequality follows from $4(2t^2+4t+2)-3(4t^2+4t+3)=-(2t-1)^2<0$ for $t\ge 1$. On the other hand, $x$ is adjacent to all $4t$ vertices in $W$. Thus, by moving to $W$, the vertex $x$ obtains utility
\[
U(x,W\cup\{x\})=\frac{4t}{4t+1}\ge\frac45>\frac34,
\]
which contradicts the stability of $\C$. Therefore, $\C$ is the grand coalition. Since the grand coalition is Nash stable, it is the unique Nash stable coalition structure of $G$.

We next compare the social welfare of $\C$ with the maximum social welfare. The graph $G$ has $16t^2+22t+3$ edges: $\binom{4t+3}{2}=8t^2+10t+3$ edges in $H\cup W$, $3(2t^2+4t)=6t^2+12t$ edges between $H$ and $A$, and $2t^2$ edges between $z$ and $B$. Thus, by \Cref{prop:Bilo}, the social welfare of the grand coalition $\C$ is
\[
\frac{2(16t^2+22t+3)}{n}=\frac{32t^2+44t+6}{4t^2+8t+3}<8,
\]
where the inequality follows from $8(4t^2+8t+3)-(32t^2+44t+6)=20t+18>0$. On the other hand, consider the coalition structure consisting of $H\cup W$ and the singleton coalitions of the vertices in $A\cup B$. Since $H\cup W$ is a clique of size $4t+3$, its social welfare is $4t+2$ by \Cref{prop:clique}, and every singleton coalition has social welfare $0$. Thus, $\sw(\C^*)\ge4t+2$. Since the grand coalition is the unique Nash stable coalition structure and $n+1=4t^2+8t+4=4(t+1)^2$, we obtain
\[
\PoS(G)\ge\frac{\sw(\C^*)}{\sw(\C)}>\frac{4t+2}{8}=\frac{2(t+1)-1}{4}=\frac{\sqrt{n+1}-1}{4}.
\qedhere
\]
\end{proof}

By \Cref{thm:split:upper,thm:split:lower}, the PoS on split graphs is $\Theta(\sqrt{n})$ in the worst case.

\section{Block split graphs}\label{sec:blocksplit}
In this section, we give an upper bound on the PoS of block split graphs. To show this, we focus on the number of vertices in the clique with no pendant vertex.
We follow the convention in \Cref{sec:pre} that $K$ is a maximum clique. Since $G=(K\cup I,E)$ is assumed to be connected, every vertex in $I$ is a pendant vertex.

\subsection{Characterizing an optimal coalition structure}\label{subsection:opt:blocksplit}
In this subsection, we characterize an optimal coalition structure on a block split graph to estimate the social welfare of an optimal coalition structure.
Let $G=(K\cup I,E)$ be a block split graph.

\begin{lemma}\label{lem1}
There exists an optimal coalition structure $\C^*$ such that, for every coalition $C\in\C^*$, if $|C\cap K|\ge 3$, then $C\cap I=\emptyset$.
\end{lemma}

\begin{proof}
By \Cref{lem:connected}, let $\C^*$ be an optimal coalition structure in which every coalition is connected. Suppose that $C\in \C^*$ does not satisfy the condition.
Let $x=|C\cap K|\ge 3$ and $y=|C\cap I|>0$. Since $C$ is connected and every vertex in $I$ is pendant, every vertex in $C\cap I$ is adjacent to its unique neighbor in $C\cap K$. Hence,
\[
\sw(C)=\frac{2\binom{x}{2}+2y}{x+y}.
\]
After replacing $C$ by the clique $C\cap K$ and singleton coalitions for the vertices in $C\cap I$, the change in social welfare is
\[
(x-1)-\frac{2\binom{x}{2}+2y}{x+y}=\frac{x^2+xy-x-y - x(x-1)-2y}{x+y}
=\frac{y(x-3)}{x+y}\ge 0.
\]
Since $\C^*$ is optimal, the resulting coalition structure is also optimal.
By repeatedly applying this argument, we obtain the desired $\C^*$.
\end{proof}

We next strengthen this structural characterization.

\begin{lemma}\label{lem:opt:structure}
There exists an optimal coalition structure $\C^*$ in which
every coalition has size at least two and induces either
a clique or a star.
\end{lemma}

\begin{proof}
By \Cref{lem:connected,lem1}, we may start with an optimal coalition structure $\C^*$ in which every coalition is connected and every coalition containing at least three vertices in $K$ is a clique.

We first observe that every nonsingleton coalition induces either a clique or a star. Indeed, this is immediate unless a coalition contains exactly two vertices of $K$ and pendant vertices adjacent to both of them. Such a coalition is a double star. If the two sides have $x_1,x_2\ge 1$ leaves, respectively, then its social welfare is
\[
\frac{2(x_1+x_2+1)}{x_1+x_2+2}<2,
\]
whereas splitting it into two stars gives social welfare
\[
\frac{2x_1}{x_1+1}+\frac{2x_2}{x_2+1}\ge 2,
\]
contradicting optimality.

It remains to eliminate singleton coalitions. Among the optimal coalition structures satisfying the above property, choose $\C^*$ with the minimum number of singletons.

Suppose first that $\{u\}\in\C^*$ for some $u\in I$, and let $v\in K$ be its unique neighbor. If $v$ also forms a singleton coalition, merging the two singleton coalitions increases the social welfare, contradicting optimality.
If $v$ belongs to a clique $C$ of size $c\ge 3$, replace $C$ and $\{u\}$ by $C\setminus\{v\}$ and $\{u,v\}$. The social welfare does not change, since
$(c-1)+(1-1)=(c-2)+(2-1)$.
Otherwise, the coalition containing $v$ is a star (a clique of size two may also be regarded as a star). If $v$ is its center, adding $u$ as a new leaf increases its social welfare.
If $v$ is a leaf of a star with $\ell\ge2$ leaves, detach $v$ and form the coalition $\{u,v\}$; the change in social welfare is
\[
\left(1+\frac{2(\ell-1)}{\ell}\right)-\frac{2\ell}{\ell+1}
=1-\frac{2}{\ell(\ell+1)}>0.
\]
Thus, in every case, we can reduce the number of singleton coalitions without decreasing the social welfare, a contradiction.

Now suppose that $\{u\}\in\C^*$ for some $u\in K$. By the preceding argument, $u$ has no pendant neighbor, and hence $u\in Z$. Since $G$ is connected and has at least one edge, there is another vertex of $K$. If its coalition is a clique, adding $u$ to it yields either a larger clique or a star and increases the social welfare. If it is a star, we add $u$ as a leaf unless the star already has a vertex of $K$ as a leaf. In the latter case, we detach that leaf and pair it with $u$; the same calculation as above shows that the social welfare does not decrease. Again, the number of singleton coalitions decreases, a contradiction.

Hence $\C^*$ has no singleton coalition, and every coalition induces either a clique of size at least $2$ or a star.
\end{proof}

Recall that $Z$ denotes the set of vertices in $K$ that are not adjacent to any pendant vertices. Then, $K\setminus Z$ is the set of vertices in $K$ that are adjacent to a pendant vertex. As a consequence of \Cref{lem:opt:structure},
there exists an optimal
coalition structure in which each vertex in $K\setminus Z$
is the center of a star containing all its pendant neighbors,
since no pendant vertex forms a singleton coalition.

Using these lemmas, we show how the structure of an optimal coalition structure depends on $z$, the number of vertices in $K$ with no pendant vertex. In the following, the coalition $C_v$ denotes $C_v=\{v\}\cup (N(v)\cap I)$ for each vertex $v\in K\setminus Z$.

\begin{lemma}\label{lem:opt}
If $z\ge 2$, the coalition structure
$\C^*=\{C_v\mid v\in K\setminus Z\}\cup\{Z\}$
is optimal.
\end{lemma}

\begin{proof}
By \Cref{lem:opt:structure}, we may consider an optimal
coalition structure $\C$ in which every coalition is a
clique of size at least two or a star.
In particular, every vertex $v\in K\setminus Z$ is the
center of a star containing all its $p(v)\ge 1$
pendant neighbors.
Such a star may contain at most one additional vertex
from $Z$, since $Z$ is a clique.
All remaining vertices of $Z$ belong to cliques
contained in $Z$.

Let $t$ be the number of vertices in $Z$ whose coalition contains a vertex of $K\setminus Z$, and put
\[
b=\sum_{v\in K\setminus Z}\frac{2p(v)}{p(v)+1}.
\]
Adding a vertex of $Z$ as a leaf to a star centered at
$v\in K\setminus Z$ increases its social welfare by
\[
\frac{2(p(v)+1)}{p(v)+2}
-\frac{2p(v)}{p(v)+1}
=\frac{2}{(p(v)+1)(p(v)+2)}
\le\frac13.
\]
The remaining $z-t$ vertices of $Z$ contribute at most
$\max\{z-t-1,0\}$ to the social welfare, since their total welfare is maximized by forming a single clique.
Therefore,
\[
\sw(\C)
\le b+\frac{t}{3}+\max\{z-t-1,0\}.
\]
If $z>t$, we have $b+t/3+\max\{z-t-1,0\}\le b+t/3+z-t-1=b+z-2t/3-1\le b+z-1$.
Otherwise, $b+t/3+\max\{z-t-1,0\}=b+z/3$. Here, since $z\ge 2$, we have $z/3\le z-1$. Then, $b+z/3\le b+z-1$ holds.
Thus, in any case, $\sw(\C)\le b+z-1$.

On the other hand, the coalition structure
$\C^*=\{C_v\mid v\in K\setminus Z\}\cup\{Z\}$
has social welfare
$\sw(\C^*)=b+z-1.$
Since $\C$ is optimal, so is $\C^*$.
\end{proof}

Finally, we consider the remaining case.

\begin{lemma}\label{lem:opt:structure:star}
If $z\le 1$, there exists an optimal coalition structure
in which every coalition is a star centered at a vertex $v\in K\setminus Z$
and contains all pendant neighbors of $v$.
Moreover, if $z=1$, the unique vertex in $Z$ is a leaf
of a star centered at a vertex $v\in K\setminus Z$
minimizing $p(v)$.
\end{lemma}

\begin{proof}
By \Cref{lem:opt:structure}, we may consider an optimal
coalition structure $\C^*$ in which every vertex
$v\in K\setminus Z$ is the center of a star containing
all its pendant neighbors, and no singleton coalition
exists.

If $z=0$, these stars constitute $\C^*$.
If $z=1$, let $Z=\{w\}$.
Since $w$ cannot form a clique of size at least two
with vertices in $Z$ and no singleton coalition exists,
$w$ must be a leaf of one of the stars.
Thus, every coalition in $\C^*$ is a star.

Moreover, adding $w$ as a leaf to the star centered
at $v\in K\setminus Z$ increases its social welfare by
\[
\frac{2(p(v)+1)}{p(v)+2}
-\frac{2p(v)}{p(v)+1}
=\frac{2}{(p(v)+1)(p(v)+2)}.
\]
Since this quantity decreases with $p(v)$, we may
assume that $w$ belongs to a star centered at a
vertex minimizing $p(v)$.
\end{proof}

\subsection{Price of stability}

We now bound the price of stability using the optimal coalition structures characterized in \Cref{subsection:opt:blocksplit}. We show that $\PoS(G)=1$ when $z\le 1$, and $\PoS(G) < 2$ when $z\ge 2$.

\begin{lemma}\label{lem:blocksplit:upper:01}
If $z\le 1$, then $\PoS(G)=1$.
\end{lemma}
\begin{proof}
Let $K\setminus Z=\{v_1,\ldots,v_h\}$, and let
$p_i=p(v_i)\ge 1$.
By \Cref{lem:opt:structure:star}, there exists an optimal coalition
structure $\C^*$ consisting of stars centered at
$v_1,\ldots,v_h$, each containing all its pendant
neighbors.
If $z=1$, the unique vertex $w\in Z$ is an
additional leaf of the star centered at $v_a$,
where $p_a=\min_{1\le i\le h}p_i$.

We show that $\C^*$ is Nash stable.
Each pendant vertex belongs to the same coalition
as its unique neighbor, so it cannot benefit from
leaving.
If $z=1$, the utility of $w$ is $1/(p_a+2)$,
whereas joining another star centered at $v_j$
would give utility $1/(p_j+2)\le 1/(p_a+2)$ since $p_a\le p_j$.
Thus, $w$ cannot benefit from joining another star.

Finally, each center $v_i$ has utility at least
$p_i/(p_i+1)\ge 1/2$.
Suppose that $v_i$ moves to the coalition $C$ of another center $v_j$.
If $C\cap Z=\emptyset$, then the only neighbor of $v_i$ in $C$ is $v_j$, and hence its utility becomes $1/(p_j+2)\le 1/3$.
Otherwise, $C$ contains $w$, and the neighbors of $v_i$ in $C$ are $v_j$ and $w$. Hence, its utility becomes $2/(p_j+3)\le 1/2$.
Thus, no center can benefit from joining another star.
Since forming a singleton coalition gives utility
zero, $\C^*$ is Nash stable.
Therefore, $\PoS(G)=1$.
\end{proof}

We now consider the case where $z\ge2$.
In this case, $\C^*=\{C_v \mid v\in K\setminus Z\} \cup \{Z\}$ is an optimal coalition structure by \Cref{lem:opt}.
However, $\C^*$ is not necessarily stable. This is because when there exists $v\in K\setminus Z$ with $p(v)<z$, $v$ can increase its utility by deviating to the coalition $Z$.
Indeed, we have $U(v,C_v)=p(v)/(p(v)+1)<z/(z+1)=U(v,Z\cup\{v\})$.
Then, by focusing on vertices $v\in K\setminus Z$ with few pendant vertices and considering another coalition structure that is stable, we show that $\PoS(G)$ is less than $2$.

\begin{figure}[tb]
\begin{tabular}{@{}c@{\hspace{0.04\textwidth}}c@{}}
\begin{minipage}{0.48\hsize}
\centering
\resizebox{0.92\hsize}{!}{%
\begin{tikzpicture}[
  x=1cm,y=1cm,
  every node/.style={font=\large},
  bsnode/.style={circle,draw=black,fill=white,line width=.65pt,
    minimum size=4.5pt,inner sep=0pt},
  bsedge/.style={draw=black,line width=.65pt},
  bscoal/.style={draw=black!55,fill=black!9,line width=.6pt}
]
  \path[bscoal] (0,2.12) ellipse [x radius=1.05,y radius=1.05];
  \path[bscoal] (2.23,.2) ellipse [x radius=.93,y radius=.92];
  \path[bscoal,rotate around={-15:(-2.35,.38)}]
    (-2.35,.38) ellipse [x radius=1.0,y radius=.62];
  \path[bscoal] (0,-1.8) ellipse [x radius=1.42,y radius=.36];

  \coordinate (v1) at (1.8,.2);
  \coordinate (v2) at (0,1.5);
  \coordinate (v3) at (-1.8,.2);
  \coordinate (v4) at (-1.1,-1.8);
  \coordinate (v5) at (1.1,-1.8);
  \coordinate (l11) at (2.67,.76);
  \coordinate (l12) at (2.67,-.36);
  \coordinate (l21) at (-.68,2.55);
  \coordinate (l22) at (0,2.80);
  \coordinate (l23) at (.68,2.55);
  \coordinate (l31) at (-2.95,.55);
  \foreach \i/\j in {1/2,1/3,1/4,1/5,2/3,2/4,2/5,3/4,3/5,4/5}
    \draw[bsedge] (v\i)--(v\j);
  \draw[bsedge] (l11)--(v1)--(l12);
  \draw[bsedge] (l21)--(v2)--(l22) (v2)--(l23);
  \draw[bsedge] (l31)--(v3);
  \foreach \p in {v1,v2,v3,v4,v5,l11,l12,l21,l22,l23,l31}
    \node[bsnode] at (\p) {};

  \node[anchor=south,inner sep=4.5pt] at (v1) {$v_2$};
  \node[anchor=west,inner sep=4pt] at (v2) {$v_3$};
  \node[anchor=north east,inner sep=3pt] at (v3) {$v_1$};
  \node[anchor=north,inner sep=2pt] at (-1.1,-2.06) {$v_4$};
  \node[anchor=north,inner sep=2pt] at (1.1,-2.06) {$v_5$};
  \node at (2.66,1.40) {$C_{v_2}$};
  \node at (-1.32,2.94) {$C_{v_3}$};
  \node at (-2.97,-.58) {$C_{v_1}$};
  \node[anchor=west] at (1.46,-1.80) {$Z$};
\end{tikzpicture}
}
\caption{An example of an optimal coalition structure $\C^*$.}\label{fig:star}
\Description{An optimal partition of a block split graph. Every clique vertex with pendant neighbors forms a star with those neighbors, and the clique vertices without pendant neighbors form coalition Z.}
\end{minipage}&
\begin{minipage}{0.48\hsize}
\centering
\resizebox{0.92\hsize}{!}{%
\begin{tikzpicture}[
  x=1cm,y=1cm,
  every node/.style={font=\large},
  bsnode/.style={circle,draw=black,fill=white,line width=.65pt,
    minimum size=4.5pt,inner sep=0pt},
  bsedge/.style={draw=black,line width=.65pt},
  bscoal/.style={draw=black!55,fill=black!9,line width=.6pt}
]
  \path[bscoal] (0,2.12) ellipse [x radius=1.05,y radius=1.05];
  \path[bscoal] (2.23,.2) ellipse [x radius=.93,y radius=.92];
  \path[bscoal]
    (-3.37,.83)
    .. controls (-2.82,1.20) and (-.35,.18) .. (.55,-.86)
    .. controls (1.18,-1.41) and (1.66,-2.09) .. (1.13,-2.32)
    .. controls (.35,-2.65) and (-1.01,-2.31) .. (-1.64,-1.87)
    .. controls (-2.68,-1.16) and (-3.73,.25) .. cycle;

  \coordinate (v1) at (1.8,.2);
  \coordinate (v2) at (0,1.5);
  \coordinate (v3) at (-1.8,.2);
  \coordinate (v4) at (-1.1,-1.8);
  \coordinate (v5) at (1.1,-1.8);
  \coordinate (l11) at (2.67,.76);
  \coordinate (l12) at (2.67,-.36);
  \coordinate (l21) at (-.68,2.55);
  \coordinate (l22) at (0,2.80);
  \coordinate (l23) at (.68,2.55);
  \coordinate (l31) at (-2.95,.55);
  \foreach \i/\j in {1/2,1/3,1/4,1/5,2/3,2/4,2/5,3/4,3/5,4/5}
    \draw[bsedge] (v\i)--(v\j);
  \draw[bsedge] (l11)--(v1)--(l12);
  \draw[bsedge] (l21)--(v2)--(l22) (v2)--(l23);
  \draw[bsedge] (l31)--(v3);
  \foreach \p in {v1,v2,v3,v4,v5,l11,l12,l21,l22,l23,l31}
    \node[bsnode] at (\p) {};

  \node[anchor=south,inner sep=4.5pt] at (v1) {$v_2$};
  \node[anchor=west,inner sep=4pt] at (v2) {$v_3$};
  \node[anchor=north east,inner sep=3pt] at (v3) {$v_1$};
  \node at (-1.48,-1.64) {$v_4$};
  \node at (.98,-2.09) {$v_5$};
  \node at (2.66,1.40) {$C_{v_2}$};
  \node at (-1.32,2.94) {$C_{v_3}$};
  \node[anchor=south] at (-2.90,1.05) {$C_Z$};
\end{tikzpicture}
}
\caption{An example of a stable coalition structure corresponding to $\C^*$.}\label{fig:stable}
\Description{A Nash stable partition of the same block split graph. Two star coalitions remain separate, and a third star is merged with the clique vertices that have no pendant neighbors.}
\end{minipage}
\end{tabular}
\end{figure}

\begin{lemma}\label{lem:blocksplit:upper}
If $z\ge 2$, then $\PoS(G)< 2$.
\end{lemma}

\begin{proof}
By \Cref{lem:opt}, the optimal coalition structure
$\C^*=\{C_v:v\in K\setminus Z\}\cup\{Z\}$ has social welfare
\begin{equation}\label{eq:sw:blocksplit:opt}
 \sw(\C^*)=z-1+\sum_{v\in K\setminus Z}\frac{2p(v)}{p(v)+1}.
\end{equation}

We construct a stable coalition structure by merging selected star
coalitions with $Z$.
Let $K\setminus Z=\{v_1,\ldots,v_h\}$ and $p_i=p({v_i})$, where $p_1\le\cdots\le p_h$.
Initially, let $Y=\emptyset$, $q=z$, and $\hat{p}=0$.
We process the vertices in this order. As long as
\begin{equation}\label{eq:revised-blocksplit-merge}
 p_i(\hat{p}+1)<q,
\end{equation}
we add $v_i$ to $Y$ and update $q\leftarrow q+1$ and
$\hat{p}\leftarrow \hat{p}+p_i$. We stop when this condition fails for the first time or all vertices have been processed. Note that these merges only define a coalition structure and are not a sequence of unilateral deviations.
When the procedure terminates, let $Y=\{v_1,\ldots,v_y\}$, and define
\[
 C_Z=Z\cup Y\cup(N(Y)\cap I),\qquad
 \C=\{C_Z\}\cup\{C_{v_j}:y<j\le h\}.
\]
Then, $q=z+y$, $\hat{p}=\sum_{i=1}^{y}p_i$, and $|C_Z|=q+\hat{p}$.
Moreover, the stopping  rule and the ordering of the vertices imply
\begin{equation}\label{eq:revised-blocksplit-stop}
p_j(\hat{p}+1)\ge q\qquad(y<j\le h).
\end{equation}
For example, for the optimal coalition structure $\C^*$ in \Cref{fig:star}, where $z=2$, only $v_1$, which has one pendant vertex, is added to $Y$, and we obtain the coalition structure $\C$ in \Cref{fig:stable}.

First, we bound the utilities of the clique vertices in $C_Z$.
If $y=0$, then $q=z\ge2$ and $\hat{p}=0$, and hence every vertex in $C_Z=Z$
has utility $(z-1)/z\ge 1/2$.
Suppose that $y\ge1$.
Since~\eqref{eq:revised-blocksplit-merge} holds immediately before $v_y$ is added to $Y$, we have
\begin{equation}\label{eq:revised-blocksplit-last}
 q-1>p_y(\hat{p}-p_y+1).
\end{equation}
Using~\eqref{eq:revised-blocksplit-last}, we bound the utilities of the vertices in $Z$ and those in $Y$.

Consider the vertices in $Z$.
Each vertex in $Z$ is adjacent to the other $q-1$ vertices of $Z\cup Y$ and to no pendant vertex, and hence its utility in $C_Z$ is $(q-1)/(q+\hat{p})$.
Since $p_y \ge1$, we have $p_y(\hat{p}-p_y+1)=p_y(\hat{p}-p_y)+p_y \ge \hat{p}-p_y+p_y = \hat{p}$.
Since $q$ and $\hat{p}$ are integers, it follows from~\eqref{eq:revised-blocksplit-last} that $q\ge \hat{p}+2$, and hence
\begin{equation}\label{eq:revised-blocksplit-Z}
 U(v',C_Z)=\frac{q-1}{q+\hat{p}}\ge \frac{q-1}{2q-2}=\frac12\qquad(v'\in Z).
\end{equation}

Consider next the vertices in $Y$.
Each $v_i\in Y$ is adjacent to the other $q-1$ vertices of $Z\cup Y$ and to its $p_i$ pendant neighbors in $C_Z$, and hence $U(v_i,C_Z)=(q-1+p_i)/(q+\hat{p})$.
Moreover, we have $p_i(\hat{p}-p_i)\le p_y(\hat{p}-p_y)$ for every $i$ with $1\le i\le y$. Indeed, equality holds for $i=y$, and for $i<y$, the inequality follows from
\[
 p_y(\hat{p}-p_y)-p_i(\hat{p}-p_i)=(p_y -p_i)(\hat{p}-p_y-p_i)\ge0,
\]
since $p_y \ge p_i$ and $\hat{p}-p_y \ge p_i$.
Consequently, by~\eqref{eq:revised-blocksplit-last}, we have $q-1>p_y(\hat{p}-p_y)\ge p_i(\hat{p}-p_i)$, and hence
\begin{align}
 U(v_i,C_Z)-\frac{p_i}{p_i+1}
 &=\frac{q-1+p_i}{q+\hat{p}}-\frac{p_i}{p_i+1}\notag\\
 &=\frac{q-1-p_i(\hat{p}-p_i)}{(q+\hat{p})(p_i+1)}>0.
 \label{eq:revised-blocksplit-center}
\end{align}
Since $p_i/(p_i+1)\ge1/2$, it follows from~\eqref{eq:revised-blocksplit-Z} and~\eqref{eq:revised-blocksplit-center} that every clique vertex in $C_Z$ has utility at least $1/2$.
This also holds if $y=0$, as shown above.

Next, we show that $\C$ is Nash stable.
Every pendant vertex is in the same coalition as its unique neighbor, and thus it obtains utility zero by leaving the coalition.
Moreover, if a clique vertex moves to a star $C_{v_\ell}$ other than its own coalition, then its only neighbor there is $v_\ell$, and hence its utility becomes $1/(p_\ell+2)\le1/3$.
Forming a singleton coalition gives utility zero.
Thus, a clique vertex with utility at least $1/2$ cannot benefit from these deviations.
Consider first a vertex $v_j$ with $y<j\le h$, which is the center of the star $C_{v_j}$.
Its utility is $p_j/(p_j+1)\ge1/2$ since $p_j\ge1$.
If $v_j$ moves to $C_Z$, then its neighbors in $C_Z$ are the $q$ vertices of $Z\cup Y$, and hence its utility becomes $q/(q+\hat{p}+1)$, which is at most
$p_j/(p_j+1)=U(v_j,C_{v_j})$ by~\eqref{eq:revised-blocksplit-stop}, since $q/(q+\hat{p}+1)\le p_j/(p_j+1)$ is equivalent to $q\le p_j(\hat{p}+1)$.
Hence, $v_j$ is stable.
Consider next the clique vertices in $C_Z$.
Since every coalition in $\C$ other than $C_Z$ is a star, each of them can only move to a star or form a singleton coalition.
Moreover, each of them has utility at least $1/2$, as shown above.
Hence, they are stable.
Thus, $\C$ is Nash stable.
In particular, if $p(v)\ge z$ for every $v\in K\setminus Z$, then no vertex is added to $Y$.
In this case, $\C=\C^*$, and hence $\PoS(G)=1$.

We now bound $\sw(\C)$ from below. Since every utility is nonnegative, we count only the utilities of the clique vertices.
The $z$ vertices in $Z$ have utility at least $1/2$, as shown above.
Moreover, each $v_i$ with $1\le i\le y$ has utility greater than $p_i/(p_i+1)$ by~\eqref{eq:revised-blocksplit-center}, and each $v_j$ with $y<j\le h$ has utility $p_j/(p_j+1)$.
Hence, by the expression of $\sw(\C^*)$ in \eqref{eq:sw:blocksplit:opt}, we obtain
\[
 \sw(\C)
 \ge\frac z2+\sum_{i=1}^{h}\frac{p_i}{p_i+1}
 =\frac{\sw(\C^*)+1}{2}.
\]
Since $\C$ is stable, the maximum social welfare over stable coalition structures is at least $\sw(\C)$.
Therefore,
\[
 \PoS(G)\le\frac{\sw(\C^*)}{\sw(\C)}
 \le\frac{2\sw(\C^*)}{\sw(\C^*)+1}<2.
 \qedhere
\]
\end{proof}

By \Cref{lem:disconnected,lem:blocksplit:upper:01,lem:blocksplit:upper},
we have $\PoS(G)<2$ for every block split graph $G$.
\begin{theorem}\label{thm:blocksplit:pos2}
   For every block split graph $G$, $\PoS(G)<2$.
\end{theorem}
This bound is tight, since Bil\`o et al.~\cite[Theorem~6]{Bilo2018} give block split graphs whose PoS tends to $2$.

\section{\texorpdfstring{Concluding remarks}{Concluding remarks}}\label{sec:conclusion}
In this paper, we studied the PoS of simple symmetric FHGs on graphs.
We showed that the PoS is $\Theta(n)$ on general graphs and $\Theta(\sqrt{n})$ on split graphs in the worst case.
On the other hand, it is at most $\tau(G)$ on every graph $G$ with at least one edge and less than $2$ on block split graphs.
Together with the upper bound of $18/7$ for triangle-free graphs~\cite{Bilo2018}, these results show that triangles can make the PoS unbounded.

Our results have three implications for coalition formation in graphs.
Note that they concern the worst case over networks and the best stable outcome in simple symmetric FHGs.
First, requiring Nash stability can cause a large loss of welfare.
In some graphs, even the best stable outcome attains only an $O(1/n)$ fraction of the maximum social welfare, and this occurs even on sparse graphs including graphs of treewidth two.
Second, the loss of welfare is small if a small number of agents are involved in all relationships.
Indeed, the PoS is at most the vertex cover number, that is, the minimum number of agents such that every relationship involves at least one of them.
In contrast, a small treewidth does not bound the loss.
Third, in core--periphery networks, the ties between the core and the periphery matter.
For split graphs, which model such networks~\cite{BorgattiE00}, the PoS is less than $2$ if every peripheral agent has at most one tie to the core, and it can be $\Theta(\sqrt{n})$ otherwise.

Several questions remain open.
It would be interesting to close the constant-factor gaps in our bounds for general graphs and split graphs.
It also remains open which structural graph parameters other than the vertex cover number bound the PoS.

\section*{AI disclosure}
We used ChatGPT to derive \Cref{thm:pos:2tree,thm:split:lower} together with their proofs.
We also used ChatGPT to improve the term $\min\{n/2,\tau(G)n/(n-1)\}$ in the upper bound of \Cref{thm:pos:general} obtained by the authors to $\min\{n/4,\tau(G)\}$.
For block split graphs, we had proved an upper bound of $3$ on the PoS, and we used ChatGPT to improve this bound to $2$ (\Cref{thm:blocksplit:pos2}).
The proof of \Cref{thm:blocksplit:pos2} builds on several observations and lemmas that we had obtained.
Moreover, we used ChatGPT and Claude to draft several parts of the manuscript, to create the TikZ code for the figures, to proofread the manuscript, to check some of the proofs, and to search for related work.
We take full responsibility for the content of this paper.

\begin{acks}
This work is partially supported by JSPS KAKENHI Grant Numbers
JP22H00513, JP23H04388, JP25K03077, and JST, CRONOS, Japan Grant Number JPMJCS24K2.

\end{acks}

\bibliographystyle{ACM-Reference-Format}
\bibliography{bibliography}

\end{document}